\documentclass[
  aps,
  prx,
  reprint,
  superscriptaddress,
  longbibliography,
  amsmath,
  amssymb,
  amsfonts,
  floatfix
]{revtex4-2}

\usepackage[T1]{fontenc}
\usepackage[utf8]{inputenc}
\usepackage{bm}
\usepackage{mathtools}
\usepackage{physics}
\usepackage{graphicx}
\usepackage{xcolor}
\usepackage[colorlinks=true,allcolors=blue]{hyperref}
\usepackage[capitalize,nameinlink]{cleveref}

\usepackage{comment}

\usepackage{float} 

\newcommand{\id}{\mathbb I}
\newcommand{\SU}{\mathrm{SU}(2)}

\newcommand{\<}{\langle}
\renewcommand{\>}{\rangle}

\begin{document}

\title{Time-optimal control of periodic quantum systems}

\author{Anna Makarevich}
\email{These authors have equally contributed to this work}
\affiliation{School of Physics and Engineering, ITMO University, Saint  Petersburg 197198, Russia}

\author{Maxim Mazanov}
\email{These authors have equally contributed to this work}
\affiliation{School of Physics and Engineering, ITMO University, Saint  Petersburg 197198, Russia}

\author{Andrei A. Stepanenko}
\affiliation{London Institute for Mathematical Sciences, Royal Institution, London, UK}
\affiliation{School of Physics and Engineering, ITMO University, Saint  Petersburg 197198, Russia}

\author{Maxim A. Gorlach}
\email{m.gorlach@metalab.ifmo.ru}
\affiliation{School of Physics and Engineering, ITMO University, Saint  Petersburg 197198, Russia}

\begin{abstract}
We derive a family of time-optimal protocols enabling the fastest possible control of Bloch-like quantum states in spatially periodic lattices with the constrained couplings which cyclically vary in time. We illustrate this methodology for the Su-Schrieffer-Heeger model by analytically deriving the time-optimal solutions corresponding to the loops on the generalized Bloch sphere. Some of these loops accumulate a $\pi$ phase shift over a single driving period, 
possess nontrivial Floquet spectral winding and feature quantized nonadiabatic transport. 
Furthermore, we prove global time optimality of a space-periodic $- i \hat{\sigma}_z$ gate and other continuous gate families acting within a prescribed Bloch sector. 
\end{abstract}


\maketitle


\section{Introduction}

Rapid preparation of quantum states is of paramount importance in quantum technologies defining the ultimate speed of quantum gates and algorithms. However, the speed of quantum evolution is fundamentally limited: preparing the desired quantum state with unit fidelity requires time $T\geq T_{QSL}$, where the lower bound on the evolution time is known as the quantum speed limit~\cite{Deffner2017}. The existence of such minimal time was recognized in the early work by Mandelstam and Tamm~\cite{Mandelstam} who derived for the orthogonal initial and final states $T_{QSL}=\hbar\pi/(2\Delta E)$, where $\Delta E$ is the energy uncertainty of the system.

Nevertheless, the Mandelstam-Tamm limit overlooks an important aspect: for practical quantum systems, not all matrix elements of the Hamiltonian can be controlled and switched to the necessary strength. Therefore, in reality, $T_{QSL}$ is higher and its specific value largely depends on the structure of the constraints imposed on the Hamiltonian of a quantum system. Recently, this has attracted the renewed attention~\cite{Bukov2019,Tran2021,AnthonyChen2023} and resulted in the geometric interpretation of quantum evolution~\cite{Anandan1990} and quantum speed limit~\cite{Jones2010,Wang2015,Bukov2019}. Conceptually, the initial and final quantum states can be viewed as points in the projective space, the constraints on the Hamiltonian dictate the curvature, while $T_{QSL}$ is proportional to the length of the geodesic connecting the points of interest. Such geometric interpretation reveals fruitful connections to quantum geometry simultaneously explored in condensed matter physics~\cite{Peotta2015,Gao2023,Torma2023}.  

Despite the advances in understanding the nature of the quantum speed limit, the practical ways to steer large-scale quantum systems in a time-optimal way are practically uncharted. Several recent exceptions include time-optimal preparation of various quantum states in the chain of 50 spins~\cite{Orozco2024}, time-optimal transfer of a single-particle excitation in a lattice of 100 nearest-neighbor-coupled qubits~\cite{Stepanenko2025} with a recent generalization towards large-scale lattice of 10 000 qubits~\cite{stepanenko2025arxiv}. However, with the exception of Ref.~\cite{stepanenko2025arxiv}, these works do not reach even the present-day scales of experimentally realized quantum systems.

To alleviate these difficulties, two strategies were adopted. One approach is to abandon the time-optimality requirement and focus instead on maximizing the fidelity of quantum state preparation~\cite{Murphy2010}. The latter can be achieved by using such numerical methods of quantum optimal control as GRAPE~\cite{Khaneja2005}, CRAB~\cite{Doria2011} or Krotov method~\cite{Goerz2019}. While certainly useful, these techniques do not guarantee time-optimality and, depending on the settings, can converge to the solutions non-optimal in terms of the evolution time.

Another line of thought is to start from adiabatic quantum protocols which ensure perfect fidelity and disorder robustness at the expense of infinitely large evolution time, and construct their accelerated versions using shortcuts to adiabaticity~\cite{GueryOdelin2019,Berry2009}. Recently, these ideas were applied to the optimal control leading to fruitful developments~\cite{Malikis2022,Schindler2024,Song2024,WangeSong2025,Wenjie2025,WangeSongPRL2025}. However, this leaves out of sight the protocols that do not exist in the adiabatic limit and replaces time-optimality requirement by the adiabaticity condition, i.e. mode crosstalk suppression.

On the other hand, a promising way to probe the quantum speed limit in relatively small quantum systems is provided by the {\it quantum brachistochrone technique}~\cite{Carlini2006,Carlini2007,Koike2022}, which is a variational method aiming to find the geodesic between the specified quantum states given the constraints on the system Hamiltonian. Previously, this method was shown to efficiently handle small-scale systems~\cite{Carlini2011,ZhenWang2025,Meinersen2024} yielding sometimes analytical solutions~\cite{Chernova2025}, but the extension towards larger systems remained elusive until very recently~\cite{stepanenko2025arxiv}.

In this Article, we bring these strands together and develop a general framework to compute the time-optimal control of spatially periodic, i.e. effectively infinite, quantum systems. Though our analysis is based on the quantum brachistochrone method, we resolve the scalability issue showing that the periodicity of the system makes the problem  tractable. At the same time, we abandon the adiabaticity requirement 
and only require strict periodicity of the protocol in time. 
As a specific application, we consider the transport of Bloch-type quantum states in a periodically driven tight-binding lattice. While featuring some parallels with the celebrated Thouless pump~\cite{Thouless1983,Citro2023,Lorenzo2018,Malikis2022}, some of the derived protocols appear to be essentially non-adiabatic, ensuring the fastest cyclic transport of a quantum state in a lattice under the prescribed constraint on the couplings.

The rest of the Article is organized as follows. In Section~\ref{sec:Equations} we summarize our technique in the most general form suitable for application to various periodic Hamiltonians. Section~\ref{sec:SSH} illustrates our methodology on the example of the celebrated Su-Schrieffer-Heeger (SSH) model with the time-varying couplings. 
Section~\ref{sec:SSH2} describes the time-optimal SSH controls which admit simple classification due to the similarity of the resulting quantum brachistochrone and nonlinear pendulum equations. 
Section~\ref{sec:adiabaticity} assesses the non-adiabaticity of the optimal solutions. 
Section~\ref{sec:Invariant} reveals the topological nature of the obtained geodesics in the form of quantized Floquet invariant which guarantees quantization of the pumped charge. 
Section~\ref{sec:gates} further develops optimal space-time periodic gates based on the same optimal control solutions. 
Finally, we discuss the obtained results and conclude in Sec.~\ref{sec:Discussion}.

\section{General approach}\label{sec:Equations}

To derive the equations describing time-optimal evolution, we employ the variational quantum brachistochrone approach constructing the cost functional in the following form~\cite{stepanenko2025arxiv}:
\begin{eqnarray}
    \label{eq:action}
    S &=& \frac{1}{2}\,\int_0^\tau \Tr\,\hat{H}^2\,dt + \int_0^\tau \Tr(\hat{H}\hat{D})dt \nonumber\\&& + \int_0^\tau \Tr(\hat{R}(\partial_t\hat{\rho}+i[\hat{H},\hat{\rho}]))dt\;.
\end{eqnarray}
Here the first term embodies the constraint on the Hamiltonian matrix elements by requiring that $\Tr\hat{H}^2 = 2J_0^2=\text{const}$. For instance, in the case of the tight-binding nearest-neighbor-coupled lattice this constrains the sum of squares of the couplings. 
Note that for the Hamiltonians considered here minimum-time evolution under fixed quadratic coupling constraint is equivalent to minimization of the coupling resource under fixed evolution time~\cite{Stepanenko2025}.

The second term in Eq.~\eqref{eq:action} includes the operator $\hat{D}=\sum_k\lambda_k\hat{D}_k$ with the time-dependent Lagrange multipliers $\lambda_k$. This forbids some of the contributions $\hat{D}_k$ to the Hamiltonian by ensuring that $\text{Tr}(\hat{H}\hat{D}_k)=0$ at all moments of time. An example of such kind could be long-range couplings which are strongly suppressed in many physical systems. Finally, the third term ensures that the density matrix $\hat{\rho}=\ket{\psi}\bra{\psi}$ evolves according to von Neumann equation, while $\hat{R}$ is an auxiliary Hermitian Lagrange multiplier matrix. 

We aim to minimize the functional Eq.~\eqref{eq:action} to find the control protocol transferring pure quantum state $\hat{\rho} = \ket{\psi}\bra{\psi}$ within the minimal possible time $\tau$ between the given initial $\hat{\rho}(0)$ and target $\hat{\rho}(\tau)$ states. 

Variation with respect to $\lambda_k$ and $\hat{R}$ recovers the constraints on the structure of the Hamiltonian and von Neumann equation for the density matrix. Variation with respect to $\hat{\rho}$ yields the evolution of Lagrange multiplier matrix
\begin{equation*}
\partial_t\hat{R}+i\,[\hat{H},\hat{R}]=0\:,
\end{equation*}
which means that $\hat{R}(t)=\hat{U}(t)\,\hat{R}(0)\,\hat{U}^\dagger(t)$, where $\hat{U}(t)$ is the evolution operator.

Finally, varying with respect to $\hat{H}$ and introducing the notation
\begin{equation}\label{eq:LaxDef}
    \hat{L}=i[\hat{R},\hat{\rho}]\:,
\end{equation}
we recover
\begin{equation}
\hat{L}=\hat{H}+\hat{D}\:.
\end{equation}
Given that $\hat{\rho}(t)=\hat{U}(t)\,\hat{\rho}(0)\,\hat{U}^\dagger(t)$, the operator $\hat{L}$ follows the same law and hence satisfies the following equation
\begin{equation}\label{eq:QBE1}
\partial_t\,\hat{L}+i\,[\hat{H},\hat{L}]=0\:.
\end{equation}
known as quantum brachistochrone equation~\cite{Carlini2006,Carlini2007,Koike2022}.

While the direct solution to Eq.~\eqref{eq:QBE1} could be challenging, the complexity of the problem is strongly reduced by observing that $-i\hat{H}$ and $\hat{L}$ form the Lax pair~\cite{stepanenko2025arxiv}. Together with Eq.~\eqref{eq:LaxDef} this ensures the following form of the Lax operator~\cite{stepanenko2025arxiv}:
\begin{eqnarray}\label{eq:LaxDef2}
    \hat{L}(t)=L_0 \ket{\alpha(t)}\bra{\alpha(t)}-L_0\,\ket{\beta(t)}\bra{\beta(t)}\;,
\end{eqnarray}
where $L_0$ is time-independent constant, while $\ket{\alpha(t)}$ and $\ket{\beta(t)}$ are time-dependent eigenvectors of the Lax operator normalized to unity $\<\alpha|\alpha\>=\<\beta|\beta\>=1$ and orthogonal to each other $\<\alpha|\beta\>=0$.

If the evolution of $\ket{\alpha}$ and $\ket{\beta}$ is found, the wave function is restored as~\cite{stepanenko2025arxiv}
\begin{equation}\label{eq:WaveFuncDef}
\ket{\psi(t)}=\frac{1}{\sqrt{2}}\,\left(\ket{\alpha(t)}+\ket{\beta(t)}\right)\:,
\end{equation}
while the time-dependent Hamiltonian of the system is obtained by tracing out the constraint matrices from Eq.~\eqref{eq:LaxDef2}. For the system described by $N\times N$ Hamiltonian, this framework reduces the number of unknown variables from approximately $N^2$ (elements of Hamiltonian, Lagrange multipliers, components of wave function) down to $2\,N$ (components of the two Lax eigenvectors) providing a suitable scheme to treat large-scale quantum systems.

In turn, the eigenvectors of the Lax operator $\ket{\alpha}$ and $\ket{\beta}$ evolve according to the usual Schr{\"o}dinger equation
\begin{eqnarray}
    \label{eq:sha}    i\,\partial_t\ket{\alpha}&=&\hat{H}\ket{\alpha}\;,\\
    \label{eq:shb}    i\,\partial_t\ket{\beta}&=&\hat{H}\ket{\beta}\;.
\end{eqnarray}
The initial and boundary conditions for these vectors are recovered from Eq.~\eqref{eq:WaveFuncDef} written at $t=0$ and $t=\tau$.
If instead we are interested in the periodic evolution such that the state of the system is restored after the period $T$ of the drive, periodic boundary conditions should be imposed: $\hat{\rho}(0) = \hat{\rho}(T)$ or 
\begin{equation}
\label{endpoint}
\ket{\psi(T)} = \ket{\psi(0)}\,e^{i\theta}\:,    
\end{equation}
where $\theta$ is a phase accumulated during one period of the drive. 
For cyclic evolution, the endpoint condition~\eqref{endpoint} alone does not define a nonzero minimum evolution time. We therefore classify phase-closed brachistochrone extremals and identify the shortest periods within the corresponding families of solutions.

In this Article, we are interested in periodic quantum systems whose Hamiltonian satisfies translational invariance $\hat{T} \hat{H} \hat{T}^\dagger = \hat{H}$, where $\hat{T}$ is the translation operator. Accordingly, we assume that the Hamiltonian is composed of  translationally invariant matrices $\hat{A}_n$ such that $\hat{T} \hat{A}_n \hat{T}^\dagger = \hat{A}_n$. These matrices can always be normalized via $\Tr(\hat{A}_m \hat{A}_n) = \delta_{m n}$, while their commutator $i[\hat{A}_m , \hat{A}_n]$ also respects translation symmetry.

The Lax operator of the translationally invariant system generally has two parts: $\hat{L}=\hat{L}^A+\hat{L}^N$. The first one commutes with the translation, while the second does not. At the same time, the Hamiltonian of the system has translational invariance at all times. Quantum brachistochrone equation~\eqref{eq:QBE1} then guarantees that the equation for the translationally invariant part $\hat{L}^A$ is decoupled from the equation for $\hat{L}^N$, isolating translationally invariant dynamics. Note that the complete decoupling of the translationally invariant part can only happen if the initial quantum state $\ket{\psi(0)}$ respects the translational symmetry as well, as analyzed further in the Supplementary Materials~\cite{Supplement} (Sec.~I).

In turn, the eigenvectors of the operator $\hat{L}^A$ are also translationally invariant and therefore have only $M$ independent entries each, where $M$ is the number of sites in the unit cell. As a result, full time-optimal dynamics of a periodic quantum system is encoded just in $2\,M$ variables, unlocking an access to rich and previously unexplored physics.

Note that the discussed periodic driving conserves Bloch wave number $k$ of the pumped quantum state, which can be readily proved:
\begin{equation}
\partial_t\, e^{ik}=\partial_t\,\left<\psi\right|\hat{T}\left|\psi\right>=i\left<\psi\right|[\hat{H},\hat{T}]\left|\psi\right>=0\:,
\end{equation}
where $\hat{T}$ is the translation operator. Therefore, Bloch momentum $k$ serves as a time-independent parameter of the problem.

Similar to finite-lattice protocols transferring between the prescribed quantum states $\ket{\psi_i}$ and $\ket{\psi_f}$, we compare the periodic protocols by the metric $J_0\,T$~\cite{Stepanenko2025}, where $J_0$ is the available resource, e.g. sum of squares of the couplings, and $T$ is the drive period within which the system transfers between the two equivalent states. 
This metric is directly incorporated into our variational formulation, and the time-optimal solution corresponds to the local extremum of $J_0\,T$.
However, 
the undefined nature of the initial and final quantum states in space-time-periodic systems motivates an additional metric
\begin{equation}\label{eq:FOM}
\zeta
=
\frac{Q}{J_0\,T}\:.
\end{equation}
Here $Q$ is the charge pumped through the system during one period $T$ of the driving for the prescribed coupling resource $J_0$. The charge is given by $
Q=\int_0^Tj_{12}\,dt=\int_0^Tj_{21}\,dt
$, where $j_{12}$ and $j_{21}$ are the intra- and inter-cell probability currents. Physically, this parameter measures how much of the probability is transported through the system per unit time given fixed coupling resource $J_0$. 
Note that this metric compares the protocols with the different structure of the Bloch function on the same footing.

\begin{figure}[b!]
    \centering
    \includegraphics[width=0.99\columnwidth]{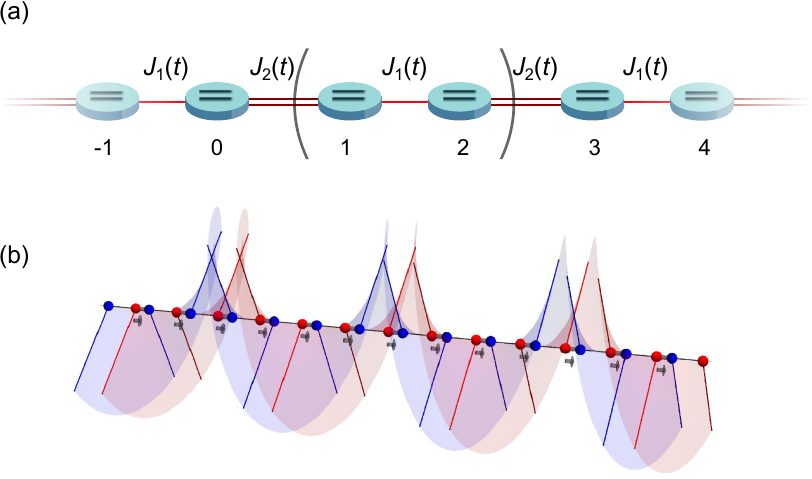}
    \caption{
    (a) Schematic of the Su-Schrieffer-Heeger (SSH) model. The couplings $J_1(t)$ and $J_2(t)$ are modulated in time while keeping lattice periodicity. Brackets show the unit cell choice. 
    (b) Snapshot of the locally time-optimal non-adiabatic pumping process of the Bloch state with $k=\pi/2$. Blue and red circles show lattice sites from the two sublattices, arrows indicate probability current, and spirals show phase distribution of the wave function on the two sublattices interpolated from the individual phases shown by the thin lines. During the modulation period, phase spirals at the different sublattices move in the opposite directions with abrupt shifts, contrasting with the  adiabatic scenario when they move uniformly in one direction. 
    }
    \label{fig:Fig1}
\end{figure}

\section{Governing equations for the periodic Su-Schrieffer-Heeger model}\label{sec:SSH}

To illustrate our methodology for periodic quantum systems, we choose a simple two-band model~-- the Su-Schrieffer-Heeger (SSH) tight-binding lattice~\cite{Su1979Jun} which has $M=2$ sites in the unit cell and two coupling constants: $J_{1}$ and $J_2$, as illustrated in Fig.~\ref{fig:Fig1}(a). The transport is achieved by modulating the coupling constants $J_{1,2}$ in time. As the unit cell contains two sites, the Bloch wave function is two-component, which allows us to visualize the dynamics of the quantum state on a Bloch sphere.

Even though the model has only two bands, it already features such nontrivial effects as non-adiabatic pumping, nontrivial Aharonov-Anandan and Floquet phases. As we demonstrate below, some of the found time-optimal pumping protocols do not have an adiabatic limit. This opens a prospect to transport the quantum state without varying the on-site energies, which contrasts with the minimal adiabatic model of Thouless pumping~\cite{Thouless1983} in the Rice-Mele lattice~\cite{RiceMele1982}.

To derive the governing equations for the periodic lattice, we examine a finite but extended SSH array consisting of $N\gg 1$ sites. Without loss of generality, the number of sites $N$ is assumed odd. The Hamiltonian of the lattice reads
\begin{equation}
\label{H_decomposition}
    \hat{H}
    = 
    J_1(t)\,\hat{A}_1\, \sqrt{N-1}  + 
    J_2(t)\,\hat{A}_2\, \sqrt{N-1} 
    , 
\end{equation}
where the traceless matrices $\hat{A}_{1,2}$ capture the nearest-neighbor coupling via
\begin{gather}
\label{A_matrices1}
\hat{A}_1 = \frac{1}{\sqrt{N-1}} \sum_{n=1}^{\frac{N-1}{2}}\,\left( | 2n-1 \rangle \langle 2n | + | 2n \rangle \langle 2n-1 | \right)
    ,\\
\label{A_matrices2}
\hat{A}_2 = \frac{1}{\sqrt{N-1}} \sum_{n=1}^{\frac{N-1}{2}}\left( | 2n \rangle \langle 2n+1 | + | 2n+1 \rangle \langle 2n |\right), 
\end{gather}
with the normalization $\Tr\,\hat{A}_{1}^2=\Tr\,\hat{A}_2^2 = 1$, $\Tr(\hat{A}_{1} \hat{A}_{2} ) = 0$. 
As $\hat{H}=\hat{L}-\hat{D}$ and $\Tr(\hat{A}_{1,2} \hat{D}) = 0$, the couplings $J_1(t)$, $J_2(t)$ are calculated as 
\begin{equation}
\label{JfromH}
J_{1,2} = \frac{ \Tr(\hat{H} \hat{A}_{1,2}) }{ \sqrt{N-1} } = \frac{ \Tr(\hat{L} \hat{A}_{1,2}) }{ \sqrt{N-1} }\:.
\end{equation} 
Using Eq.~\eqref{eq:LaxDef2} and periodicity of $\ket{\alpha}$ and $\ket{\beta}$ vectors, this yields the expressions in terms of the Lax eigenvectors 
\begin{eqnarray}
\label{Js_eq_Th1}
    J_1(t) &=& L_0 \Re (\alpha_1 \alpha_2^* - \beta_1 \beta_2^*) = L_0 z'
    , \\
\label{Js_eq_Th2}
     J_2(t) &=& L_0 \Re ((\alpha_1 \alpha_2^* - \beta_1 \beta_2^*)\, e^{i k}) 
     = \nonumber \\ 
    && J_1 \cos{k} - L_0 z'' \sin{k}
    , 
\end{eqnarray}
where we define $z \equiv \alpha_1 \alpha_2^* - \beta_1 \beta_2^*$, with $z' = \Re z$ and $z'' = \Im z $. Note that the situation of even $N$ is treated analogously and yields the same Eqs.~\eqref{Js_eq_Th1}-\eqref{Js_eq_Th2}, see Sec.~II of the Supplementary Materials~\cite{Supplement}. From now on, we abstract from the finite size of the lattice and study perfectly periodic system, which in the given $k$-sector corresponds to the Bloch Hamiltonian 
\begin{equation}
\label{H_k_simple}
\hat{H}_k(t) = \bigl[J_1(t) + J_2(t) \cos{k} \bigr]\,\sigma_x
+
J_2(t) \sin{k} \,\sigma_y
, 
\end{equation} 
$\sigma_{x,y}$ being Pauli matrices. The entire dynamics of the optimally controlled SSH lattice is governed by $L_0$ constant and three real dynamical variables $J_1(t)$, $J_2(t)$ and
\begin{equation} \label{eq19}
\Omega(t)\equiv-L_0\,\sin k\,\left(|\alpha_1|^2 - |\alpha_2|^2 -|\beta_1|^2 + |\beta_2|^2\right)\:.
\end{equation}
As we derive in Sec.~III of the Supplementary Materials~\cite{Supplement}, they evolve according to the set of coupled differential equations
\begin{eqnarray}
\label{SSH_eq_1}
    && \dot{\Omega}(t) = 4 \cos{k}\, (J_1^2 - J_2^2)
    , \\
\label{SSH_eq_2}
    && \dot{J_1}(t) = - \Omega\, J_2 
    , \\
\label{SSH_eq_3}
    && \dot{J_2}(t) = \Omega\, J_1
    . 
\end{eqnarray}
As expected, Eqs.~\eqref{SSH_eq_2}-\eqref{SSH_eq_3} yield that the sum $J_1^2+J^2_2=J_0^2$ is constant in time. In turn, the Lax eigenvectors read 
\begin{align}
\label{alpha_SSH}
    & | \alpha \rangle = C e^{i \theta_\alpha} \left\{ J_2 - J_1 e^{-i k} ,\, i (L_0 \sin{k} + \Omega/2) \right\} 
    , \\
\label{beta_SSH}
    & | \beta \rangle = -i\,e^{i\theta_0}\,\sigma_y\,\ket{\alpha^*},
\end{align}
where the normalization constant is given by
\begin{equation}
\label{C_SSH}
C=\left[2L_0\,\sin k\,\left(L_0\,\sin k+\Omega/2\right)\right]^{-1/2} 
, 
\end{equation}
and the phase of the $\ket{\alpha}$ vector evolves as
\begin{equation}
    \label{theta_beta-dot}
    \dot{\theta}_\alpha(t)
    = -\frac{2 J_0^2 \sin{k}}{2 L_0 \sin k + \Omega(t)}
. 
\end{equation}
Due to Eq.~\eqref{eq:WaveFuncDef}, the closure of the trajectory on a Bloch sphere after the modulation period sets the constraint on the one-period phase increment \begin{equation}
\label{periodic_closure_condition}
|\Delta_\alpha| = |\theta_\alpha (T) - \theta_\alpha (0)| = \pi N_\theta , 
\end{equation}
with positive integer windings $N_\theta$ and with the smallest possible winding $\Delta_\alpha = \pm\pi$. 

Specific choice of $k$, $N_\theta$ and the initial phase $\theta_0$ uniquely fixes the dynamics of the couplings $J_{1,2}$ and defines a specific transport protocol. At the same time, $L_0$ constant is determined from the equation
\begin{equation}
	L_0^2\sin^2 k = J_0^2 - 2J_1J_2\cos k + \frac{\Omega^2(t)}{4},
	\label{eq:L0_general}
\end{equation}
which is a consequence of orthogonality $\langle \alpha | \beta \rangle = 0$.

In the following, we focus on the solutions corresponding to $0 \leq k \leq \pi$, while symmetry of the Bloch Hamiltonian $\hat{H}_{-k}(t)=\hat{\sigma}_x \hat{H}_k(t) \hat{\sigma}_x$ maps them onto the solutions for $-\pi \leq k \leq 0$ according to $|\psi_{-k}(t)\rangle = \hat{\sigma}_x|\psi_k(t)\rangle$. The Lax and evolution operators transform similarly, $\hat{L}_{-k}(t)=\hat{\sigma}_x \hat{L}_k(t) \hat{\sigma}_x$ and $\hat{U}_{-k}(t) = \hat{\sigma}_x \hat{U}_k(t) \hat{\sigma}_x$, while the intra- and inter-cell probability currents change sign, $j_{12,21}(-k,t)=-j_{12,21}(k,t)$.

\section{Time-optimal periodic transfer protocols}\label{sec:SSH2}

\begin{figure}[t!]
    \centering
    \includegraphics[width=0.90\columnwidth]{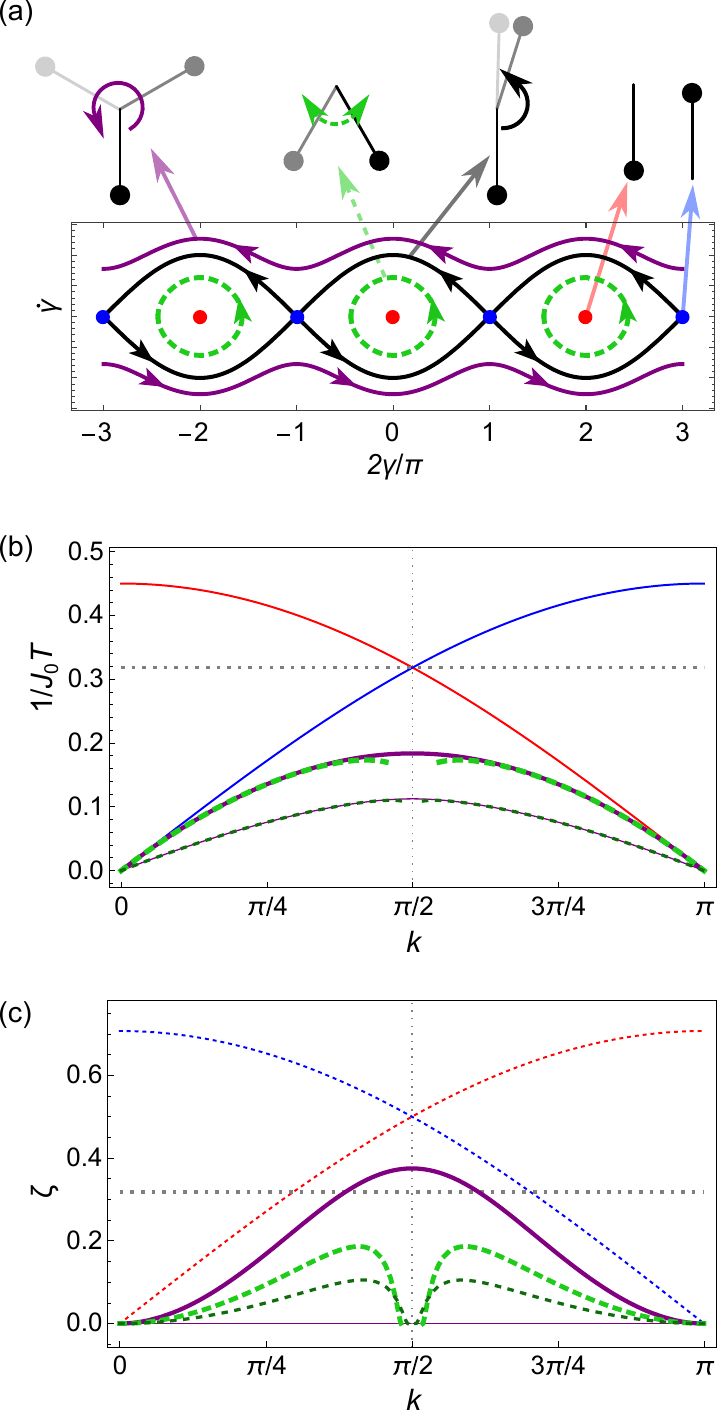}
    \caption{
    (a) Four types of solutions in the effective pendulum equation Eq.~\eqref{eq:gate_pendulum}.
    (b) Normalized inverse period $1/(J_0T)$ of the protocol versus Bloch momentum $k$ for the four types of solutions: 
    equilibrium-$\gamma$ solutions corresponding to anti-phase constant couplings $J_1= - J_2$ (blue line) 
    and 
    equal constant couplings $J_1=J_2$ (red line); 
    rotating-$\gamma$ solution for $s_1 = -1$ (where $s_1$ defines the rotation direction) and windings $N_\theta = 1, 2$ (thick and thin purple lines, respectively); 
    librating-$\gamma$ solutions for the windings $N_\theta = 2,3$ (light and dark green dashed lines, respectively). The stepwise switching protocol is shown by the gray dotted line for reference. Separatrix solution has an infinite period and is not shown. 
    (c) Transfer efficiency $\zeta = Q/(J_0T)$ for the same representative rotating protocols, 
    librating solutions for the windings $N_\theta = 3,5$ (light and dark green dashed lines, respectively). Constant-coupling time-optimal protocols feature $\zeta = 0$; dashed red and blue lines represent the dynamics of the eigenstates of the static Hamiltonians. 
    }
    \label{fig:Fig1.5}
\end{figure}

Equations~\eqref{SSH_eq_1}-\eqref{SSH_eq_3} for the optimally controlled SSH lattice possess the set of solutions which can be found analytically. To obtain these solutions in the simplest form, we recast the governing equations as 
	\begin{eqnarray}
		\label{SSH_eq_1s}
		&& \dot{\Omega}(t) = 4 \cos{k} \cdot p \cdot m 
		, \\
		\label{SSH_eq_2s}
		&& \dot{p}(t) = \Omega \cdot m 
		, \\
		\label{SSH_eq_3s}
		&& \dot{m}(t) = - \Omega \cdot p 
		, 
	\end{eqnarray}
where $p(t)=J_1 + J_2$, $m(t)=J_1 - J_2$. 
As $p^2+m^2=2J_0^2$ is conserved, it is convenient to introduce an angular variable $\gamma$ according to
\begin{eqnarray}
\label{eq:gate_gamma_def}
p &=& \sqrt{2}J_0\cos\gamma, \\
\label{eq:gate_gamma_def2}
m &=& \sqrt{2}J_0\sin\gamma, \\ 
\label{eq:gate_gamma_def3}
\Omega &=& -\dot\gamma
. 
\end{eqnarray}
The original couplings read 
$
J_{1,2} = J_0 
(\cos\gamma\pm\sin\gamma) / \sqrt{2}. 
$
Substituting Eqs.~\eqref{eq:gate_gamma_def}-\eqref{eq:gate_gamma_def3} into Eq.~\eqref{SSH_eq_1s}, we obtain 
\begin{equation}
\label{eq:gate_pendulum}
\ddot\gamma=-\frac{K}{2}\sin(2\gamma),
\end{equation}
where $K = 8J_0^2\cos k$. 
Thus, the three governing equations reduce to an integrable nonlinear pendulum equation, where the sign of $K$ determines the stable equilibria and the allowed types of motion. Within each such type, the closure condition Eq.~\eqref{periodic_closure_condition} selects the solutions with time-periodic density matrix. Furthermore, multiplication of Eq.~\eqref{eq:gate_pendulum} by $2\dot\gamma$ yields the conserved quantity, which in mechanical case is the pendulum energy: 
\begin{equation}
\label{eq:gate_energy}
x=\dot\gamma^2+K\sin^2\gamma
=
4L_0^2\sin^2 k-4J_0^2(1-\cos k), 
\end{equation}
where Eq.~\eqref{eq:L0_general} is used. Depending on the sign of the $K$ constant and the integral of motion $x$, the pendulum equation~\eqref{eq:gate_pendulum} supports four types of solutions: stationary solutions at the stable and unstable equilibria, rotating solutions, librations around the stable equilibria, and the separatrix, see Fig.~\ref{fig:Fig1.5}(a). 
Note that stability of the equilibrium here refers to the nonlinear Lax optimal control equations, 
while the actual quantum dynamics under the resulting control protocols is unitary and therefore stable, i.e. does not amplify perturbations of the initial quantum state.

Finally, using Eqs.~\eqref{eq:gate_gamma_def}-\eqref{eq:gate_gamma_def3} it is convenient to write the Bloch Hamiltonian Eq.~\eqref{H_k_simple} in the form 
\begin{equation}
\label{H_k_Sigma}
\hat{H}_k
=
E_+ \cos\gamma\,\hat{\Sigma}_+ + E_- \sin\gamma\,\hat{\Sigma}_-
, 
\end{equation}
where 
\begin{eqnarray}
\label{E_pm}
    E_+=\sqrt{2}J_0\cos(k/2), 
    \quad 
    E_-=\sqrt{2}J_0\sin(k/2) 
\end{eqnarray}
and
\begin{eqnarray}
\label{Sigma_p}
    & \hat{\Sigma}_+=\cos(k/2)\hat{\sigma}_x+\sin(k/2)\hat{\sigma}_y, 
    \nonumber \\
\label{Sigma_m}
    &\hat{\Sigma}_-=\sin(k/2)\hat{\sigma}_x-\cos(k/2)\hat{\sigma}_y
    . 
\end{eqnarray}
In this form, $\gamma$ parametrizes the available Hamiltonians on the ellipse with the principal amplitudes $E_+$ and $E_-$.

\subsection{Stationary-$\gamma$ solutions}

We first consider the equilibria of the effective nonlinear pendulum with $\dot{\gamma} = 0$ (thus, $\Omega = 0$), which correspond to the protocols with static couplings, $\dot{J}_1 = \dot{J}_2 = 0$. In this case, the global phase~\eqref{theta_beta-dot} evolves via 
\begin{equation}
    \dot \theta_\alpha = - \frac{J^2 _0}{L_0} \equiv - E.
\end{equation} 
The Lax eigenvectors~\eqref{alpha_SSH}-\eqref{C_SSH} can be written thus as 
\begin{align}
    &\ket{\alpha} = e^{- i E t} \ket{\alpha(0)}
    ,\\
    &\ket{\beta} = e^{ i E t} \ket{\beta(0)}.
\end{align}
Writing the Schr\"odinger equations~\eqref{eq:sha}-\eqref{eq:shb} for the Lax eigenvectors simply yields
\begin{align}
    &\hat{H} \ket{\alpha(0)} = E \ket{\alpha(0)}
    ,\\
    &\hat{H} \ket{\beta(0)} = - E \ket{\beta(0)}\:.
\end{align}
Therefore, $\ket{\alpha}$ and $\ket{\beta}$ are the stationary states of the Hamiltonian with energies $\pm E$. 

Furthermore, the density matrix corresponding to the wavefunction~\eqref{eq:WaveFuncDef} then has the form $\hat{\rho} = (\ket{\alpha(0)}\bra{\alpha(0)} + \ket{\beta(0)}\bra{\beta(0)} + e^{-2 i E t} \ket{\alpha(0)}\bra{\beta(0)} + e^{2 i E t} \ket{\beta(0)}\bra{\alpha(0)}) / 2$. Thus, over the period of the protocol defined by the lowest-winding condition $|\Delta_\alpha| = \pi$~\eqref{periodic_closure_condition} 
\begin{equation}
    T = \frac{\pi}{E}, 
\end{equation}
the average off-diagonal density matrix elements vanish, $\overline{\rho}_{12} = \psi_1 \psi_2^* = 0$. 
Defining the probability currents as 
$ j_{12}(t)= 2 J_1(t) \operatorname{Im}(\psi_1 \psi_2^*) $, 
$ j_{21}(t)= 2 J_2(t) \operatorname{Im}(e^{- i k} \psi_2 \psi_1^*) $, 
we find that the time-average currents 
vanish identically, $\overline{j}_{12} = \overline{j}_{21} = 0$, as does the parameter $\zeta = Q/(J_0 T) = \overline{j}_{12} / J_0 = 0$.

For $\cos k\ne0$, the equilibria of Eq.~\eqref{eq:gate_pendulum} satisfy $\sin(2\gamma)=0$. 
They correspond to the following four cases when both couplings remain constant throughout the protocol: 
\begin{eqnarray}
\label{eq:gate_equilibria}
p=\pm\sqrt{2}J_0,\quad m=0,
& J_1=J_2=\pm J_0/\sqrt{2},\\
\label{eq:gate_equilibria2}
p=0,\quad m=\pm\sqrt{2}J_0,
& J_1=-J_2=\pm J_0/\sqrt{2}.
\end{eqnarray}
Such constant controls generate rotations about the two principal axes of the Bloch-sphere, see Fig.~\ref{fig:Fig3}(a,e). 
Note that the cases with simultaneously sign-flipped couplings $(\tilde{J}_1, \tilde{J}_2) = (-J_1, -J_2)$ correspond to the Bloch Hamiltonian $\tilde{\hat{H}}_{k}(t) = - \hat{H}_{k}(t) = \hat{\sigma}_z \hat{H}_k(t) \hat{\sigma}_z$ with the solutions obtained via $|\tilde{\psi}_{k}(t)\rangle = \hat{\sigma}_z|\psi_k(t)\rangle$. Thus, it is sufficient to explore two of the four cases in Eqs.~\eqref{eq:gate_equilibria}-\eqref{eq:gate_equilibria2}.

We first examine the solution $J_1 = J_2 = J = J_0 / \sqrt{2}$. For the constant couplings Eq.~\eqref{eq:L0_general} takes the form
\begin{equation}
    L^2_0 \sin^2 k = J^2 _0\, (1 - \cos k) = 2 J^2 _0 \sin^2 \frac{k}{2}
\end{equation}
and the global phase~\eqref{theta_beta-dot} thus evolves via 
\begin{equation}
    \dot \theta_\alpha = - \frac{J^2 _0}{L_0} = -2 J \cos \frac{k}{2}.
\end{equation}
Using Eqs.~\eqref{alpha_SSH}-\eqref{C_SSH}, we can write the Lax eigenvectors 
\begin{align}
    &\ket{\alpha} = C e^{i \theta_\alpha (t)} \left\{ J_2-J_1e^{-ik},\; i\,L_0\sin k \right\}
    ,\\
    &\ket{\beta} = -i\,e^{i\theta_0}\,\hat{\sigma}_y\,\ket{\alpha^*}.
\end{align}
Here $J_2-J_1e^{-ik}=2iJ\sin\frac{k}{2}\,e^{-ik/2}$ and $L_0\sin k=2J\sin\frac{k}{2}$.
According to Eq.~\eqref{eq:WaveFuncDef}, the wave function then reads 
\begin{equation}
    \ket{\psi}=e^{i\theta_0/2}
    \begin{pmatrix}
        i\,e^{-ik/4}\cos\!\left(\theta_\alpha(t)-\dfrac{\theta_0}{2}-\dfrac{k}{4}\right)\\
        -\,e^{ik/4}\sin\!\left(\theta_\alpha(t)-\dfrac{\theta_0}{2}-\dfrac{k}{4}\right)
    \end{pmatrix}. 
\end{equation}

For the second constant-coupling configuration, $J_1=-J_2=J = J_0 / \sqrt2$. 
Eq.~\eqref{eq:L0_general} yields
\begin{equation}
    L^2_0 \sin^2 k = J^2_0 (1 + \cos k) = 2 J^2_0 \cos^2 \frac{k}{2},
\end{equation}
with the $L_0\sin k=2J\cos(k/2)$, and
\begin{equation}
    \dot \theta_\alpha = - \frac{J^2_0}{L_0} = -2 J \sin \frac{k}{2}.
\end{equation}
The Lax eigenvectors have the same form,
but with $J_2-J_1e^{-ik}=-2J\cos\frac{k}{2}\,e^{-ik/2}$, so after normalization and removal of the global phase the wave function reads 
\begin{equation}
		\ket{\psi}=e^{i(\theta_0/2-\pi/4)}
		\begin{pmatrix}
			e^{-ik/4}\sin (\theta_\alpha(t)-\dfrac{\theta_0}{2}-\dfrac{k}{4}-\dfrac{\pi}{4})\\[2mm]
			-\,e^{ik/4}\cos (\theta_\alpha(t)-\dfrac{\theta_0}{2}-\dfrac{k}{4}-\dfrac{\pi}{4})
		\end{pmatrix}. 
\end{equation}

Finally, for the case $\cos k = 0$, $K=0$ and every static $\gamma$ is the equilibrium of Eq.~\eqref{eq:gate_pendulum}; thus, any static couplings satisfying $J_1^2 + J_2^2 = J_0^2$ provide the solution to the governing Eqs.~\eqref{SSH_eq_1}-\eqref{SSH_eq_3}. 

Interestingly, the constant-coupling solutions are the fastest in the derived family of time-optimal protocols, see Fig.~\ref{fig:Fig1.5}(b). However, all these solutions feature $\zeta=0$, i.e. there is no probability transfer during the protocol. Such result is understandable as  quantum brachistochrone optimization above minimizes the quantity $J_0\,T$ without specifying whether there is any nontrivial charge transport or not.

It can be shown (Supplementary Materials~\cite{Supplement}, Sec.~VI) that the probability transport can be restored and globally maximized by requiring that the \textit{eigenstates} of the same static Hamiltonian correspond to $\ket{\alpha}$ and $\ket{\beta}$ vectors. While having no particular period and not being the time-optimal extrema, these protocols instead maximize $\zeta$ [see dashed curves in Fig.~\ref{fig:Fig1.5}(c)]. This highlights the distinction between the minimization of the protocol duration $T$ done here and maximization of the average probability current (i.e. $\zeta$ maximization) relevant for the efficient transfer.

\subsection{Rotating-$\gamma$ solutions}

\begin{figure*}[ht!]
    \centering
    \includegraphics[width=0.95\textwidth]{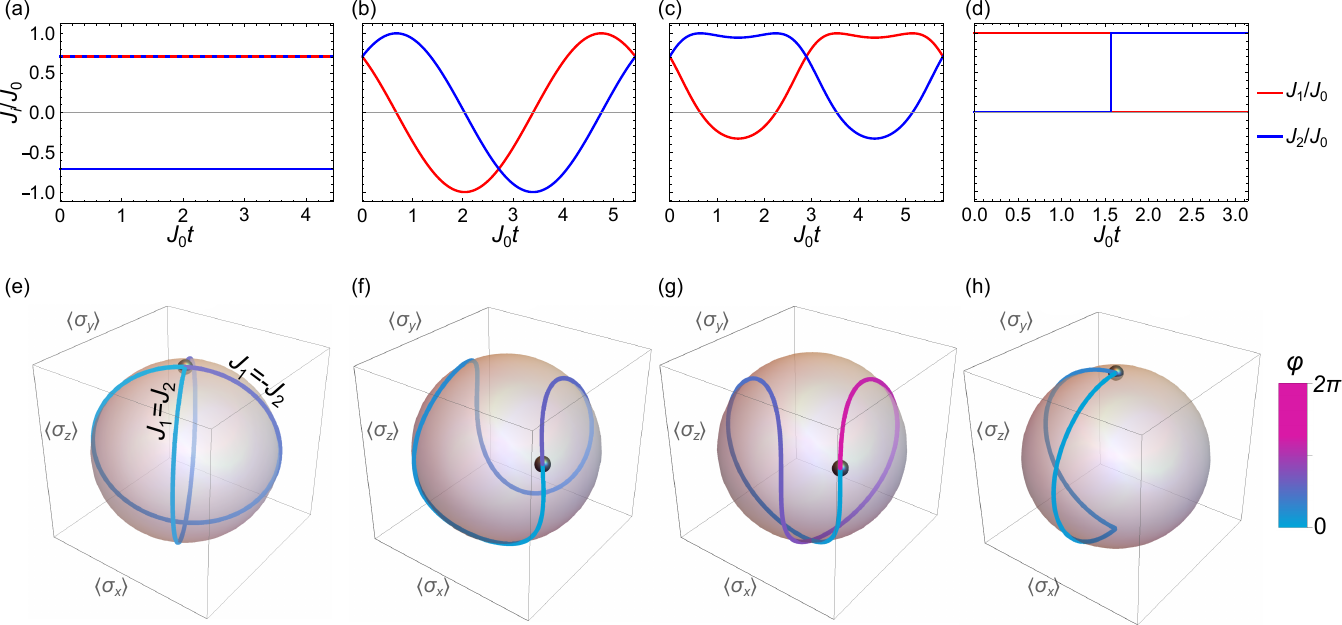}
    \caption{
    Time-dependence of the normalized couplings (a-d) and single-period Bloch sphere trajectories with color-coded accumulated wavefunction phase $\varphi$ in the constant-phase-velocity gauge (e-h), for the three optimal protocols and one benchmark stepwise-switching protocol at representative wavevectors: 
    constant-coupling solution $J_1 = \pm J_2$ at $k=\pi / 3$ (a,e), 
    rotating-$\gamma$ solution at $k = \pi / 2$ with 
    $ N_\theta = 1 $ (b,f), 
    librating-$\gamma$ solution at $k = 0.4 \pi$ with 
    $ N_\theta = 2 $ (c,g), 
    and 
    stepwise-switching benchmark at $k = \pi / 2$ (d,h). 
    Both rotating and librating solutions  shown here have the lowest possible windings $N_\theta$, being the fastest in their respective families [Fig.~\ref{fig:Fig1.5}]. 
    The starting and the final points on the Bloch sphere are marked by the black dot. 
    }
    \label{fig:Fig3}
\end{figure*}

Rotating-$\gamma$ solutions of Eq.~\eqref{eq:gate_pendulum} correspond to $x>\max\{0,K\}$, for which $\gamma$ increases or decreases monotonously. Introducing 
\begin{equation}
\Omega_0
=
\sqrt{x}>0,\quad
\phi
=
\frac{K}{x}
=
\frac{8J_0^2\cos k}{\Omega_0^2},
\quad 
u
=
\Omega_0(t-t_0),
\end{equation}
where $t_0$ is an arbitrary time shift, these solutions read 
\begin{equation}
\label{eq:gate_rot_gamma}
\gamma(t)
=
\pm_1 \operatorname{am}(u,\phi)
+ 
\frac{1 \mp_2 1}{2}\pi 
, 
\end{equation}
where two independent sign choices are possible: $\pm_{1,2}$. For the sign choices $\pm_1$ and $\pm_2$, we use the notatios $s_1$ and $s_2$. The function $\operatorname{am}$ denotes the continuously unwrapped Jacobi amplitude defined through the corresponding Jacobi elliptic functions:
$
\cos[\operatorname{am}(u, \phi)]=\operatorname{cn}(u, \phi)$, 
$
\sin[\operatorname{am}(u, \phi)]=\operatorname{sn}(u, \phi)$, and 
$\phi$ denotes the Jacobi elliptic parameter (the squared elliptic modulus). 
For $K>0$, rotations require $0<\phi<1$; for $K<0$, the same expressions remain valid with $\phi<0$. 
Eqs.~\eqref{eq:gate_gamma_def}-\eqref{eq:gate_gamma_def3} yield 
\begin{eqnarray}
\label{eq:gate_rot_Omega}
\Omega(t)&=&\mp_{1} \Omega_0
             \operatorname{dn}(u,\phi),\\
\label{eq:gate_rot_p}
p(t)&=&\pm_{2} \sqrt{2}J_0
             \operatorname{cn}(u,\phi),\\
\label{eq:gate_rot_m}
m(t)&=&\pm_{1} \pm_{2} \sqrt{2}J_0
             \operatorname{sn}(u,\phi). 
\end{eqnarray}
Finally, the couplings $J_{1} = (p + m)/2$, $J_{2} = (p - m)/2$ are recovered as 
\begin{eqnarray}
    \label{J1_SSH}
    && J_1(t) = \pm_{2} \frac{J_0}{\sqrt{2}} \, \left( \operatorname{cn}(u , \phi) \pm_1 \operatorname{sn}(u , \phi) \right) 
    , \\
    \label{J2_SSH}
    && J_2(t) = \pm_{2} \frac{J_0}{\sqrt{2}} \, \left( \operatorname{cn}(u , \phi) \mp_1 \operatorname{sn}(u , \phi) \right) 
    . 
\end{eqnarray}
The modulation period is thus 
\begin{equation}
    \label{T_SSH}
    T_{\rm rot} = \frac{4 \mathbf K(\phi)}{\Omega_0}\:, 
\end{equation}
where $\mathbf K$ is the complete elliptic integral of the first kind. Applying the Jacobi functions identity $\mathrm{dn}^2(\Omega_0 t,\phi)=1-\phi\,\mathrm{sn}^2(\Omega_0 t,\phi)$ to Eq.~\eqref{eq:L0_general}, we find
\begin{eqnarray}
    \label{L0sin_SSH}
    && L_0^2 \sin^2{k} = \frac{4 J_0^2 ( 1 - \cos{k} ) + \Omega_0^2}{4},
\end{eqnarray}
while the phase evolution $\theta_\alpha (t)$ is captured by Eq.~\eqref{theta_beta-dot} with $\Omega(t)$ from Eq.~\eqref{eq:gate_rot_Omega}. 
The phase $\Delta_\alpha$ acquired during one modulation cycle is given by the complete elliptic integral of the $3^\text{rd}$ kind $\Pi$: 
\begin{equation}
    \label{DeltaBeta_1}
    \Delta_\alpha = \mp_{1} \pi \operatorname{sgn}(k) - \frac{4 L_0(1+\cos k)}{\Omega_0} \Pi\left(\left.-\frac{2 \cos k}{1-\cos k} \right\rvert\, \phi\right)
    , 
\end{equation}
with $k \in [-\pi, \pi]$. 
As proved in Supplementary Materials~\cite{Supplement}, Section V, the two shortest phase-closed rotating solutions satiasying~\eqref{periodic_closure_condition} correspond to $(N_\theta,s_1)=(1,-1)$ and $(3,+1)$ and have equal periods, where $s_1$ corresponds to $\pm_1$ sign choice above. All other phase-closed rotating solutions have longer periods. Below we primarily focus on the branch $(N_\theta,s_1)=(1,-1)$.
In such case, the wavefunction $| \psi(t) \rangle$ after one full period returns to itself with a Floquet phase $\pi$. 

Equation~\eqref{DeltaBeta_1} fixes the relation between $\Omega_0/J_0$, $L_0/J_0$ and $TJ_0$. We find that the normalized period $T J_0$ diverges for $k$ close to $0$ or $\pi$ (see Supplementary Materials~\cite{Supplement}, Section V).

Furthermore, the special case $k = \pi/2$ admits a closed-form solution in terms of elementary functions. At this wave number, the elliptic modulus vanishes, $\phi = 4\cos k\big|_{k=\pi/2} = 0$, and the Jacobi elliptic functions reduce to their trigonometric limits: 
$\operatorname{dn}(\Omega t, 0) = 1$,
$\operatorname{cn}(\Omega t, 0) = \cos\Omega t$, 
$\operatorname{sn}(\Omega t, 0) = \sin\Omega t$. 
Thus, the solutions~\eqref{eq:gate_rot_Omega}-\eqref{eq:gate_rot_m} read 
\begin{eqnarray}
    &&\Omega(t)=\mp_1\,\Omega_0 \,,   \label{eq:Osol}\\
    &&p(t) = \pm_2\, \sqrt{2}J_0 \cos(\Omega_0 t) \,, \label{eq:psol}\\
    &&m(t) = \pm_1\!\pm_2\, \sqrt{2}J_0 \sin(\Omega_0 t) . \label{eq:msol}
\end{eqnarray}
Up to a choice of the time origin, the couplings have the form 
\begin{eqnarray}
    &&J_1(t) = J_0 \cos(\Omega_0 t) \,,  \label{eq:J1sol}\\
    &&J_2(t) = J_0 \sin(\Omega_0 t) \,. \label{eq:J2sol}
\end{eqnarray}
We use the normalization conditions $\langle \alpha|\alpha \rangle = 1$, $\langle \beta|\beta \rangle = 1$, $\langle \alpha|\beta \rangle = 0$, 
together with the known relations $z = \alpha_2^*\alpha_1 - \beta_2^*\beta_1 = (J_0 / L_0) e^{-i\Omega t}$ 
and 
$\Delta = |\alpha_1|^2 - |\alpha_2|^2 - |\beta_1|^2 + |\beta_2|^2 = - \Omega / L_0$,
with solution parameter $\arg\beta_2 = \theta$.
Solving the time-dependent Schr{\"o}dinger equation yields:
\begin{align}
    \label{alpha}
    &|\alpha\rangle = C (2 J_0 e^{i(\omega-\Omega) t}, \; (\Omega + 2 L_0) e^{i\omega t}),\\
    \label{beta}
    &|\beta\rangle = C(-(\Omega +2 L_0) e^{-i\omega t} e^{i\theta_0}, \; 2 J_0 e^{-i(\omega - \Omega) t} e^{i\theta_0}),\\
    &C = ((\Omega + 2 L_0)^2 + 4 J_0^2)^{-1/2},\\
    \label{omega}
    &\omega = \frac{\Omega - 2 L_0}{2}.
\end{align}
The modulation period is $T = 2\pi/\Omega$ with constant $\Omega$. 
Equation~\eqref{L0sin_SSH} is reduced to a simple form:
\begin{equation}
    \label{eq:L01}
    4L_0^2 = 4J_0^2 + \Omega^2.
\end{equation}
In turn, Eq.~\eqref{DeltaBeta_1} reduces to $
\Delta_\alpha
=
-\pi\left(2 L_0 / \Omega_0 - 1\right)$, 
and the geodesic closure condition $\Delta_\alpha = -\pi$ therefore results in $L_0 = \Omega$. Finally, Eq.~\eqref{eq:L01} also fixes the relation $J_0= \sqrt{3} \Omega / 2$.

Using the form of the wave function $|\psi\rangle = (| \alpha\rangle + |\beta\rangle) / \sqrt{2}$ and Eqs.~\eqref{alpha}-\eqref{omega}, 
the probability current reads:
\begin{equation}
    \begin{aligned}
        j_{12}(t) &= 2 J_1(t) \operatorname{Im}(\psi_1 \psi_2^*) \\
        &=- J_0 C^2 \cos\Omega t \bigl(4 J_0^2 \sin((2L_0+\Omega) t+\theta_0) \\
        &\qquad + (\Omega + 2 L_0)^2 \sin((2L_0-\Omega) t+\theta_0)\bigr).
    \end{aligned}
    \label{eq:j12}
\end{equation}
Closed geodesics exist for any $\theta_0$. 
The maximum time-averaged current $\overline{j}_{12}(t)$, and hence the parameter $\zeta$, 
is obtained for $\theta_0 = - \pi / 2$, in which case 
\begin{align}
    j_{12}(t)=&\frac{J_0}{4L_0}\cos\Omega t\bigl((2L_0-\Omega)\cos(2L_0+\Omega)t\notag\\&+(\Omega+2L_0)\cos(2L_0-\Omega)t\bigr),
\end{align}
yielding the period-average current 
$	\overline{j}_{12}(t) = 3 J_0 / 8 $ 
and thus 
\begin{equation}
    \zeta = \frac{3}{8}. 
\end{equation}

Fig.~\ref{fig:Fig3}(b,f) shows the example of the modulated couplings [panel (b)] and wave function dynamics on the Bloch sphere [panel (f)] 
for $k=\pi/2$ and lowest-order phase winding $N_\theta = 1$. 
Interestingly, this protocol modifies to a step-wise form with two abrupt in-period sign jumps as $k$ approaches $0$ or $\pi$, while $k=\pi/2$ provides the fastest transport compared to the other values of $k$ on this branch [see Fig.~\ref{fig:Fig1.5}(b)]. 
The Bloch sphere trajectory forms a closed loop with accumulated phase $\varphi(T) = \pi$ [see Fig.~\ref{fig:Fig3}(f)]. The details of  $\varphi(t)$ dynamics depend on the chosen gauge; for definiteness, we choose the gauge $\varphi(t) = \pi t / T$.

For the higher-order integer windings $N_\theta > 1$, we find that for all such windings, the period-averaged current vanishes independently of $\theta_0$, while the Bloch-sphere trajectory features self-crossings 
(see details in the Supplementary Materials~\cite{Supplement}, Section V). 
Non-vanishing probability current is thus an additional distinction of the lowest-winding geodesic.

\subsection{Librating-$\gamma$ solutions}

Librating-$\gamma$ solutions of Eq.~\eqref{eq:gate_pendulum} correspond to oscillations of $\gamma$ about the stable equilibrium points of the potential present for $\cos{k} \neq 0$, which differ depending on the sign of $K$.

When $K>0$ and 
$0<x<K$, the angular motion oscillates around the stable equilibrium $\gamma=0$ (mod $\pi$). Defining 
\begin{equation}
\phi=\frac{x}{K}\in(0,1),\qquad
u=\sqrt{K}(t-t_0),
\end{equation}
the solutions become
\begin{eqnarray}
\label{eq:gate_libpos_Omega}
\Omega(t)&=&\mp_1 \sqrt{K\phi}\,
\operatorname{cn}(u,\phi),\\
\label{eq:gate_libpos_p}
p(t)&=&\pm_2 \sqrt{2}J_0
\operatorname{dn}(u,\phi),\\
\label{eq:gate_libpos_m}
m(t)&=& \pm_1 \pm_2 \sqrt{2\phi}J_0
\operatorname{sn}(u,\phi).
\end{eqnarray}
Equivalently,
\begin{equation}
    \label{eq:gate_libpos_gamma}
    \gamma(t)
    =
    \pm_1\arcsin\!\left[
    \sqrt{\phi}\operatorname{sn}(u,\phi)
    \right]
    +
    \frac{1\mp_2 1}{2}\pi.
\end{equation}
%

For $K<0$, 
the stable equilibrium shifts to $\gamma=\pi/2$ modulo $\pi$, while the libration interval is $K<x<0$. Writing 
\begin{equation}
\phi = \frac{x - K}{|K|}\in(0,1),\qquad
u=\sqrt{|K|}(t-t_0),
\end{equation}
we obtain
\begin{eqnarray}
\label{eq:gate_libneg_Omega}
\Omega(t)&=&\pm_1 \sqrt{|K|\phi}\,
\operatorname{cn}(u,\phi),\\
\label{eq:gate_libneg_p}
p(t)&=& \pm_1 \pm_2 \sqrt{2\phi}J_0
\operatorname{sn}(u,\phi),\\
\label{eq:gate_libneg_m}
m(t)&=& \pm_2 \sqrt{2}J_0
\operatorname{dn}(u,\phi).
\end{eqnarray}
The corresponding angular variable is
\begin{equation}
\label{eq:gate_libneg_gamma}
\gamma(t)
=
\mp_1\arcsin\!\left[
\sqrt{\phi}\operatorname{sn}(u,\phi)
\right]
+\frac{2\mp_2 1}{2}\pi.
\end{equation}
Thus, the $K<0$ librations are obtained from the $K>0$ ones by exchanging the roles of $p$ and $m$, with the corresponding change of sign of $\Omega$.

For both $K>0$ and $K<0$, the modulation period of the librating solutions is
\begin{equation}
\label{eq:gate_lib_period}
T_{\mathrm{lib}}
=
\frac{4 \mathbf K(\phi)}{\sqrt{|K|}}. 
\end{equation}
The period approaches $2\pi/\sqrt{|K|}$ for $\phi\to 0$, and diverges as $\phi\to 1$, corresponding to the separatrix between libration and rotation regimes. 

Substituting the librating solutions into Eq.~\eqref{eq:L0_general}, we obtain
\begin{equation}
\label{eq:gate_lib_L0}
L_0^2\sin^2 k
=
J_0^2(1-\cos k)
+
\frac14
\begin{cases}
K\phi, & K>0,\\
K(1-\phi), & K<0.
\end{cases}
\end{equation}

Integrating Eq.~\eqref{theta_beta-dot} over one modulation period gives the phase increment 
\begin{equation}
\label{eq:gate_lib_phase}
\Delta_\alpha
=
\begin{cases}
\displaystyle
-\frac{4L_0(1+\cos k)}{\sqrt{K}}\,
\Pi\left(
-\frac{2\phi\cos k}{1-\cos k}
\,\middle|\,\phi
\right),
& K>0,
\\[12pt]
\displaystyle
-\frac{4L_0(1-\cos k)}{\sqrt{|K|}}\,
\Pi\left(
\frac{2\phi\cos k}{1+\cos k}
\,\middle|\,\phi
\right),
& K<0. 
\end{cases}
\end{equation}
%
%
Unlike rotations, librations have zero net angular winding of $\gamma$ over one modulation period. Consequently, no additional $\pm_1\pi$ term appears in Eq.~\eqref{eq:gate_lib_phase}, and $\Delta_\alpha$ is independent of both sign choices $\pm_{1,2}$. 

Importantly, for both $0 < k < \pi/2$ and $\pi/2 < k < \pi$, 
$
\lim_{\phi\to0} |\Delta_\alpha| > \pi
$. 
Consequently, the smallest possible phase winding is $N_\theta=2$, while the minimum admissible winding at a given $k$ is
\begin{equation}
|N_\theta|_{\min}(k)
=
\left\lfloor
\sqrt{\frac{1+|\cos k|}{2|\cos k|}}
\right\rfloor+1,
\end{equation}
see details in the Supplementary Materials~\cite{Supplement}. Thus, each fixed-winding branch terminates at 
\begin{equation}
|\cos k|=\frac{1}{2 N_\theta^2-1}
, 
\end{equation}
with the branch cut approaching $k = \pi/2$ for larger $N_\theta$.
This cut becomes clearly visible when comparing the librating solutions with the other time-optimal solutions by period and $\zeta$, see Fig.~\ref{fig:Fig1.5}(b,c). We see that the fastest librating solution is both slower and has smaller $\zeta$ than the rotating one. 
Although $N_\theta=2$ yields the shortest librating solution wherever it exists, all even-winding librations have vanishing period-averaged current. The lowest winding allowing nonzero transport is therefore $N_\theta=3$.

Example of the librating-solution protocol and corresponding Bloch-sphere trajectory are depicted in Fig.~\ref{fig:Fig3}(c,g).

\subsection{Separatrix solutions}

The separatrix solution is the limiting case of the libration at $\phi\to1$, separating oscillatory and rotating dynamics of $\gamma$ and having the divergent period $T \rightarrow \infty$. Thus, it does not produce a periodic control protocol. Nevertheless, as we show in Section~\ref{sec:gates}, separatrix solutions are relevant for the optimal gate problem, which motivates their analysis. 

Using the identities $\operatorname{sn}(u,1)=\tanh u$ and $\operatorname{cn} (u,1)=\operatorname{dn}(u,1)=\operatorname{sech}u$, we simplify the expressions for the controls. Specifically, for $K>0$, the separatrix energy is $x=K$, and with $u=\sqrt{K}(t-t_0)$, 
\begin{eqnarray}
\label{eq:gate_seppos_Omega}
\Omega(t)&=&\mp_1 \sqrt{K}\,
                    \operatorname{sech}u,\\
\label{eq:gate_seppos_p}
p(t)&=&\pm_2 \sqrt{2}J_0
                    \operatorname{sech}u,\\
\label{eq:gate_seppos_m}
m(t)&=& \pm_1 \pm_2 \sqrt{2}J_0\tanh u.
\end{eqnarray}
Equivalently,
\begin{equation}
\label{eq:gate_seppos_gamma}
\gamma(t)
=
\pm_1\arcsin[\tanh(u)]
+\frac{1\mp_2 1}{2}\pi. 
\end{equation}
For $K<0$, the separatrix energy is $x=0$.
With $u=\sqrt{-K}(t-t_0)$,
\begin{eqnarray}
\label{eq:gate_sepneg_Omega}
\Omega(t)&=&\pm_1 \sqrt{-K}\, \operatorname{sech}u,\\
\label{eq:gate_sepneg_p}
p(t)&=& \pm_1 \pm_2 \sqrt{2}J_0 \tanh u,\\
\label{eq:gate_sepneg_m}
m(t)&=& \pm_2 \sqrt{2}J_0 \operatorname{sech}u,
\end{eqnarray}
or
\begin{equation}
\label{eq:gate_sepneg_gamma}
\gamma(t)
=
\mp_1\arcsin[\tanh(u)]
+\frac{2\mp_2 1}{2}\pi.
\end{equation}

Example of the separatrix-solution protocol and corresponding Bloch-sphere trajectory are shown in the Supplementary Materials~\cite{Supplement}, Section V. 

\subsection{Benchmark: stepwise transfer protocol}

To benchmark the derived time-optimal solutions, we  consider a celebrated stepwise transfer protocol in which the couplings $J_1$ and $J_2$ are switched on and off consecutively and instantaneously:
\begin{equation}
    J_1(t)=J_0,\quad J_2(t)=0,
    \qquad
    0\leq t<\frac{\pi}{2J_0},
\end{equation}
followed by
\begin{equation}
    J_1(t)=0,\quad J_2(t)=J_0,
    \qquad
    \frac{\pi}{2J_0}\leq t<\frac{\pi}{J_0}.
\end{equation}
After the period 
$
T=\pi / J_0
$, 
the Bloch state is transported by one lattice period, with the transported charge $Q=1$. The respective parameter $\zeta$ reads 
\begin{equation}
    \zeta_{\mathrm{step}}
    =\frac{Q}{J_0T}
    =\frac{1}{\pi}
    \approx0.318 , 
\end{equation}
and is represented by the gray dotted line in Fig.~\ref{fig:Fig1.5}(c).

Interestingly, the stepwise-switching protocol generally surpasses rotating solutions but does not reach the constant-coupling eigenstate dynamics neither in terms of period, nor in terms of the transfer efficiency $\zeta$ [Fig.~\ref{fig:Fig1.5}(b,c)]. It also has slightly lower $\zeta$ than the rotating solution close to $k=\pi/2$ [Fig.~\ref{fig:Fig1.5}(c)]. For completeness, we show the dynamics of the couplings and the corresponding Bloch-sphere trajectory in Fig.~\ref{fig:Fig3}(d,h).

\section{Adiabaticity}\label{sec:adiabaticity}

Next, we examine to which extent the obtained time‑optimal protocols can be considered adiabatic. For the protocols with the constant couplings, the dynamics is clearly adiabatic. However, time‑dependent controls require an additional analysis. To quantitatively assess the adiabaticity of the dynamics, we decompose the wave function in the basis of the instantaneous eigenstates $|\psi_n(t)\rangle$ of the Hamiltonian $\hat{H}(t)$ with the corresponding energies $E_n(t)$:
	\begin{equation}
		|\psi(t)\rangle = \sum_n c_n(t) \exp\!\left(-i\int_0^t E_n(t')\,dt'\right) |\psi_n(t)\rangle, \label{eq:expansion}
	\end{equation}
where $c_n(t)$ are the expansion coefficients. Substituting Eq.~\eqref{eq:expansion} into the Schrödinger equation $i\,\partial_t|\psi\rangle = \hat{H}|\psi\rangle$, we recover the system of equations for the coefficients $c_n(t)$, in which nonadiabatic transitions between the instantaneous states are captured by the matrix elements $\langle\psi_m|\dot{\psi}_n\rangle$. These matrix elements could be reliably neglected if
\begin{equation}\label{eq:adiabatic_param}
	\eta_{mn} = \frac{\left|\langle \psi_m|\dot{\hat{H}}|\psi_n\rangle\right|}{(E_m - E_n)^2} \ll 1, 
\end{equation}
which means that the Hamiltonian changes slowly compared to all transition frequencies $\omega_{mn} = |E_m - E_n|$ in the spectrum. A detailed derivation is provided in the Supplementary Materials~\cite{Supplement}, Sec.~IV.

We apply these ideas to our specific Bloch Hamiltonian
\begin{align}
	\hat{H}(t) = \begin{pmatrix}
			0 & J_1(t) + J_2(t) e^{-ik} \\[4pt]
			J_1(t) + J_2(t) e^{ik} & 0
		\end{pmatrix}, \label{eq:H_twolevel}
\end{align}
which features two instantaneous eigenstates with the energies
	\begin{align}
		E_{1,2}(t) = \pm \sqrt{J_1^2(t) + J_2^2(t) + 2J_1(t)J_2(t)\cos k} \label{eq:spectrum}
	\end{align}
and the normalized wave functions
	\begin{align}
		|\psi_1\rangle = \frac{1}{\sqrt{2}} \begin{pmatrix} e^{i\theta} \\ 1 \end{pmatrix}, \qquad
		|\psi_2\rangle = \frac{1}{\sqrt{2}} \begin{pmatrix} -e^{i\theta} \\ 1 \end{pmatrix}, \label{eq:eigenstates}
	\end{align}
where $\theta(t) = \arg\bigl(J_1(t) + J_2(t) e^{-ik}\bigr)$. The energy gap between the two levels is 
	$\Delta E(t) = E_+(t)-E_-(t) = 2\sqrt{J_1^2+J_2^2+2J_1J_2\cos k}$.
	
In the particular case $k=\pi/2$, the gap width becomes time-independent:
\begin{equation}
	\Delta E = 2J_0. \label{eq:constant_gap}
\end{equation}

Using Eqs.~\eqref{eq:J1sol}-\eqref{eq:J2sol}, we derive the phase $\theta(t)$ in the form $\theta(t) = \arg\bigl(J_0 e^{-i\Omega t}\bigr) = -\Omega t$. 
The non-adiabaticity parameter reads
	\begin{align}
		\eta = \left| \frac{\langle \psi_2|\dot{\hat{H}}|\psi_1\rangle}{\Delta E(t)^2} \right|
		=  \frac{\Omega}{4J_0}=\frac{\sqrt{3}}{6}\approx 0.29. \label{eq:eta_constant}
	\end{align}
Thus, the non-adiabaticity of the harmonic driving protocol at $k=\pi/2$ does not depend on time, allowing for a clean distinction between the adiabatic ($\eta \ll 1$) and non-adiabatic ($\eta \sim 1$) regimes. As the calculated $\eta$ is sizable, the transitions between the different instantaneous eigenstates are non-negligible.

A similar behavior is observed for rotating-$\gamma$ protocols for the different values of $k$, when the non-adiabaticity becomes time-dependent.

Another geometric characteristic of non-adiabaticity is the quantum metric~$g_{tt}^{(n)}$, where $n$ enumerates the eigenstates. For the time-dependent Hamiltonian $\hat{H}(t)$, the quantum metric $g_{tt}^{(n)}$ measures how fast the wave function initialized in the instantaneous eigenstate $\ket{\psi_n}$ deviates from this eigenstate, populating all other instantaneous energy levels~\cite{Anandan1990,Song2024}. An explicit expression for $g^{(n)}_{tt}$ reads
\begin{equation}
    \label{eq:metric}
    g_{tt}^{(n)} = \braket{\partial_t\psi_n}{\partial_t\psi_n} - \braket{\partial_t\psi_n}{\psi_n}\braket{\psi_n}{\partial_t\psi_n}.
\end{equation}
For the same rotating-$\gamma$ protocol with $ k = \pi/2 $, the quantum metric can be readily calculated using the analytical solution above:
\begin{equation}
    g_{tt}^{(1)}=g_{tt}^{(2)}= \frac{\Omega^2}{4}=\frac{J_0^2}{3}. 
\end{equation}
The finite value of the quantum metric indicates that the evolution is not adiabatic, which agrees with  $\eta$ calculation above.

\section{Topological Floquet invariant}\label{sec:Invariant} 

Besides non-adiabatic nature, the derived protocol with time-dependent couplings has a topological origin captured by the Floquet invariant.

At each $k$, the wave functions evolving under time-optimal control are also parametrized by the initial phase $\theta_0$: $ | \psi (k, t, \theta_0) \rangle $. This defines a two-dimensional parameter space $(k,\theta_0)$ plus the time variable. A natural  choice of the basis is suggested by Eqs.~\eqref{eq:WaveFuncDef} and~\eqref{alpha_SSH}-\eqref{beta_SSH}, 
\begin{align}
    \label{psi1}
    &| \psi_1 (k, t) \rangle \equiv | \psi (k, t, 0) \rangle 
    = 
    \frac{| \alpha (k, t) \rangle + | \beta (k, t) \rangle }{\sqrt{2}} , \\ 
    \label{psi2}
    &| \psi_2 (k, t) \rangle \equiv | \psi (k, t, \pi) \rangle 
    = 
    \frac{| \alpha (k, t) \rangle - | \beta (k, t) \rangle }{\sqrt{2}} , \\ 
    %
    &\langle \psi_i (k, t) | \psi_j (k, t) \rangle = \delta_{ij}. 
    \label{basis_2}
\end{align}
Eq.~\eqref{basis_2} follows from the normalization and mutual orthogonality of the Lax eigenvectors $| \alpha \rangle$ and $| \beta \rangle$.

We investigate the time-dependent control $\hat{H}(t,k,k_{\rm opt})$, which results in the time-optimal evolution for the specific Bloch wave number $k_{\rm opt}$. Next we compute the Floquet operator $\hat{U}_T^\text{F} (k,k_{\rm opt})$ for all $k$ from the first Brillouin zone, describing the evolution of all Bloch functions during the single modulation period. 

At each $k$, the eigenvectors $|\phi_{1,2}(k)\rangle$ of the Floquet operator define cyclic quantum evolutions. At $k=k_{\rm opt}$, phase closure implies that the entire two-dimensional Bloch sector is degenerate under the Floquet operator. The states~\eqref{psi1}-\eqref{psi2} therefore provide one possible orthonormal Floquet eigenbasis at this momentum. The basis associated with the continuous Floquet bands is selected by continuation from the neighboring momenta.

\begin{figure}[h!]
    \centering
    \includegraphics[width=0.99\linewidth]{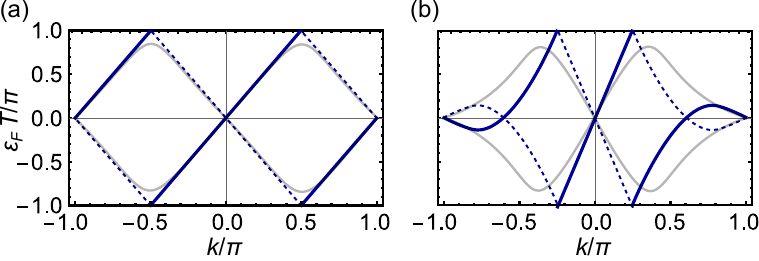}
    \caption{
    Floquet spectrum for the optimal lowest-winding rotating solutions at $k_\text{opt} = \pi / 2$ (a) and $k_\text{opt} = \pi / 4$ (b). Two distinct Floquet bands with opposite windings $\pm 2$ are shown by solid and dashed lines, respectively. 
    Floquet bands for non-optimal protocols with $J_0$ shifted by $10 \%$ in panel (a) and $1 \%$ in panel (b) are shown by the gray solid lines.
    } 
    \label{fig:SSH_Floquet_spectrum}
\end{figure}

We approximate $\hat{U}_T^\text{F} (k,k_{\rm opt})$ via the time-ordered product of unitary evolution operators at different times in the cycle, 
\begin{equation}
   \hat{U}^T_\text{F} (k) 
   \approx 
   e^{- i \delta t \hat{H}_k\left((M-1)\delta t \right)}
   ...
   e^{- i \delta t \hat{H}_k\left(\delta t \right)} 
   e^{- i \delta t \hat{H}_k\left(0 \right)}
   , 
\end{equation}
where $\delta t=T / M$, and $M \gg 1$~\cite{Kitagawa2010Dec}. 
The Floquet bands calculated for $k_\text{opt} = \pi / 2$ and $\pi/4$ are shown in Fig.~\ref{fig:SSH_Floquet_spectrum}. 
The lowest-winding optimal wavefunctions $ | \psi_{1,2} (k_{\text{opt}},t) \rangle $ after one period acquire $\pi$ phase by construction. 
Thus, the Floquet spectrum has $\varepsilon^\nu_\text{F} = \pm \pi / T$ degeneracy at $\pm k_{\text{opt}}$ (where $\nu = 1,2$), and Floquet operator diagonalizes, 
$\hat{U}_T^\text{F} (k_\text{opt}, k_\text{opt}) = -\hat{\id}$. 
For the lowest-period rotating protocols considered here, continuous sewing of the Floquet eigenstates through the degeneracies yields quasienergy branches with opposite winding numbers $W_\nu=\pm2$~\cite{Kitagawa2010Dec}, 
\begin{equation}
W_\nu
= 
\frac{T}{2 \pi} \int_{-\pi}^{\pi} d k \, \partial_k \varepsilon^\nu_\text{F}(k)
.
\end{equation}
The individual-band winding is well defined provided the corresponding Floquet eigenprojectors admit continuous periodic sewing through the quasienergy degeneracies. Perturbations that remove these degeneracies can destroy the individual-band winding,
as illustrated in Fig.~\ref{fig:SSH_Floquet_spectrum}. 
Furthermore, if the system is prepared in one of the two Floquet bands, quantized charge $Q_\nu = W_\nu$ is transported during one period of the modulation~\cite{Rudner2020May,Kitagawa2010Dec}, where $W_\nu$ is an integer winding number. 
The preparation of the system in one of the Floquet bands corresponds to equal population of Floquet eigenstates with all $k$, e.g. to a Floquet-Bloch Wannier function 
\begin{equation}
|\mathcal W_R(0)_\nu\rangle=\int_{-\pi}^{\pi}\frac{dk}{2\pi}\,e^{-ikR}|\phi_\nu(k)\rangle.
\end{equation}
where $R$ is the center of 
Wannier function in unit-cell units. 
After one modulation period, each Floquet eigenstate acquires the phase $e^{-i\varepsilon_\text{F}^\nu(k)T}$. The center of a uniformly populated Floquet-band Wannier state shifts by $\Delta X_\nu=a W_\nu$ with lattice constant $a$~\cite{Kitagawa2010Dec}, corresponding to two unit cells for $W_\nu=\pm2$ for the lowest-winding rotating Jacobi solution.

At $ k_{\mathrm{opt}}=\pi/2 $, the higher-winding rotating solutions with
$s_1=-1$ have zero $W_\nu$, 
while equally fast reverse-rotation protocol with $(N_\theta,s_1)=(3,+1)$ also has nonzero winding $W_\nu=\pm2$. At other design momenta, certain higher rotating branches and exceptional librations can likewise exhibit spectral winding, as discussed in the Supplementary Materials~\cite{Supplement}, Section V.

\section{Time-optimal gates}\label{sec:gates}

\subsection{Gate boundary conditions and the variational action}
To this moment, we considered time-optimal evolution of a specific pure quantum state with the endpoint condition $\hat\rho(0)=\hat\rho(T)$. The solutions to quantum brachistochrone equations defined the time-dependent control Hamiltonian $\hat{H}(t)$ and the wave function $\ket{\psi(t)}$. 

Below, we analyze the extension of the problem when instead of time-optimal evolution one is interested in the time-optimal unitary operations~\cite{Carlini2007}, which implement the logic gates in quantum computing.

We show below that the problem of finding time-optimal space-time-periodic quantum gate leads to the \textit{same optimal-control equations}, while the operator boundary conditions select the set of the optimal gates. In particular, we identify the globally time-optimal $- i \sigma_z$ gate, an associated  continuous two-parameter gate family, and two more globally optimal single-parameter families of gates. 
A prescribed gate $\hat{G}$ is defined through the endpoint conditions
$\hat U(0)=\hat{\id}$, $\hat U(T)=\hat G$, where $\hat{U}(t)$ is an evolution operator.

Note that the original pure-state transfer problem can be studied within the same formulation by relaxing the operator endpoint condition. Indeed, for the prescribed initial and final density matrices $\hat\rho_0$ and $\hat\rho_T$, we define the set of admissible endpoint operators
\begin{equation}
\mathcal G=
\left\{
\hat G:\,
\hat G\hat\rho_0\hat G^\dagger=\hat\rho_T
\right\}.
\end{equation}
Then the state-transfer problem corresponds to $\hat U(T)\in\mathcal G$. 
Therefore, both problems share the same bulk optimal-control equations, while different endpoint conditions select generally different trajectories from the common family of brachistochrone solutions.

For consistency, we also derive the governing equations for the optimal-gate problem from the variational formulation. 
The relevant cost functional reads 
\begin{equation}\label{eq:actionGATE}
\begin{aligned}
S_{\rm gate}={}&\frac12\int_0^T\Tr\hat H^2\, d t
+\int_0^T\Tr(\hat H\hat D)\,d t\\[-2pt]
&+\int_0^T\Tr\!\left[\hat L \bigl(i\partial_t\hat U\hat U^\dagger-\hat H\bigr)\right]d t .
\end{aligned}
\end{equation}
Compared to the formulation above, we only modify the last term. Variation by the matrix Lagrange multiplier $\hat L$ ensures the Schr\"odinger equation for the evolution operator: $i\,\partial_t\,\hat U=\hat H\,\hat U$.

As previously, 
variation with respect to $\lambda_k$ in $\hat{D}=\sum_k\lambda_k\hat{D}_k$
enforces $\Tr(\hat H\hat D_j)=0$. 
We represent the variation of the evolution operator $\delta\hat{U}$ as $\delta\hat U=-i\hat\epsilon\hat U$, where $\hat{\epsilon}$ is the Hermitian matrix with a vanishingly small norm, which vanishes at the fixed endpoints. On the trajectory satisfying the  Schr\"odinger equation, 
\begin{eqnarray}
\label{eq:action_2}
\delta(i\,(\partial_t\,\hat U)\hat U^\dagger)
&=&
\partial_t{\hat\epsilon}+i[\hat H,\hat\epsilon], \\
\delta_U S_{\rm gate}
&=&
-\int_0^T\Tr[(\partial_t{\hat L}+i[\hat H,\hat L])\hat\epsilon]\, d t.
\end{eqnarray}
Thus $\partial_t{\hat L}+i[\hat H,\hat L]=0$ and $\hat L(t)=\hat U(t)\hat L(0)\hat U^\dagger(t)$. 
Finally, free variation of $\hat H$ identifies $\hat L$ with the familiar Lax operator, $\hat L = \hat H + \hat D$, which could be chosen traceless since nonzero trace would not change the dynamics. 

Thus, $\hat L$ has the general isospectral decomposition $\hat L = \sum_\nu\lambda_\nu\ket{\alpha_\nu}\!\bra{\alpha_\nu}$; the familiar two-eigenvector representation is recovered below in a traceless $2\times2$ Bloch sector. 

Hence, we obtain the original optimal control Eqs.~\eqref{SSH_eq_1}-\eqref{SSH_eq_3}, but now with the changed costate's $\hat L$ origin, with Lax eigenvectors evolving according to Eqs.~\eqref{alpha_SSH}-\eqref{C_SSH}. In particular, the same Eq.~\eqref{theta_beta-dot} for the phase increment $\theta_\alpha$ holds. 
However, unlike the previously considered periodic-state problem, we do not impose the integer phase-closure condition: the required evolution is specified instead by the operator endpoint $\hat{U}_k(T) = \hat{G}$. 

Restricting our analysis to the translation-invariant controls $\hat T\hat H(t)\hat T^\dagger=\hat H(t)$, and employing $\hat U(0)=\id$, we obtain $\hat T\hat U(t)\hat T^\dagger = \hat U(t) $, restricting the action of the gate to space-periodic ones, $[\hat T,\hat G]=0$. 

The Fourier transformation yields $\hat U=\bigoplus_k U_k$; 
in what follows, we consider gate synthesis within the Bloch sector $0<k<\pi$. 
Variation of the action yields the Lax equation $\dot{\hat{L}}_k=-i[\hat{H}_k, \hat{L}_k]$ and the control relations 
\begin{align}
J_1 &= \frac{1}{2}\operatorname{Tr}(\hat{L}_k \hat{\sigma}_x),\\
J_2 &= \frac{1}{2}\operatorname{Tr}
\left[\hat{L}_k(\cos k\, \hat{\sigma}_x + \sin k\, \hat{\sigma}_y)\right].
\end{align}
Expressing the matrix elements of the traceless $\hat{L}_k$ through these relations and Eq.~\eqref{eq19}, we obtain 
\begin{eqnarray}
    \hat{L}_k &=& L_0(\ket\alpha\bra\alpha-\ket\beta\bra\beta) 
    \nonumber \\
    &=& 
    J_1 \hat{\sigma}_x + 
    \frac{J_2-J_1\cos k}{\sin k}\hat{\sigma}_y - \frac{\Omega}{2\sin k}\hat{\sigma}_z
    . 
\end{eqnarray}

For a particular $0<k<\pi$, the two available generators in the Bloch Hamiltonian~\eqref{H_k_simple} and their commutator span the three-dimensional group $\SU$. Thus, any unitary gate can in principle be generated. 

Therefore every global time-optimal gate is contained among the solutions of the governing Eqs.~\eqref{SSH_eq_1}-\eqref{SSH_eq_3}. The latter, in turn, include only static, rotating, librating and separatrix solutions.

\subsection{Globally time-optimal gates}

Since the Lax eigenvectors $\ket{\alpha}$ and $\ket{\beta}$ form a complete orthonormal basis and both satisfy the Schr\"odinger equation, the evolution operator can be reconstructed directly as
\begin{equation}
\label{eq:gate_spectral}
\hat{U}_k(T)
=
\ket{\alpha(T)}\bra{\alpha(0)}
+
\ket{\beta(T)}\bra{\beta(0)}.
\end{equation}
Equation~\eqref{eq:gate_spectral} therefore provides the exact gate for any of the stationary, rotating, librating, and separatrix solutions derived above.

Among these solutions, we identify several families of globally time-optimal gates.
First, we consider the target gate $\hat{G}_Z=-i \hat{\sigma}_z$. The Lax endpoint condition $\hat{L}_k(T)=\hat{G}_Z \hat{L}_k(0) \hat{G}_Z^\dagger$ requires the couplings $J_{1,2}$ to reverse sign while $\Omega$ returns to its initial value. 
Consequently, the angular variable must change by an odd multiple of $\pi$. 
Only rotating-$\gamma$ solutions can satisfy this condition in finite time.

For an increasing rotating solution with $x>\max(0,K)$, Eq.~\eqref{eq:gate_energy} gives $\dot\gamma = \sqrt{x-K\sin^2 \gamma} \equiv w_x(\gamma)$. 
Introducing the constant $\Lambda \equiv 2L_0\sin k=\sqrt{x+4E_-^2}$, we obtain from Eqs.~\eqref{eq:gate_energy} and~\eqref{E_pm} $4R^2(\gamma) \equiv \Lambda^2-\dot\gamma^2$, where $R^2(\gamma)=E_-^2\cos^2\gamma + E_+^2\sin^2\gamma$. The duration and the phase integral of a rotating half-turn ($\gamma_T-\gamma_0=\pi$) are then expressed through 
\begin{eqnarray}
\label{eq:z}
&&\tau(x)=\int_0^\pi\frac{d\gamma}{w_x(\gamma)},\\
&&\Phi(x)=
\frac{E_- E_+ \Lambda}{2} 
\int_0^\pi
\frac{d\gamma}{R^2(\gamma)w_x(\gamma)}. 
\end{eqnarray}
Here $\Phi(x)$ determines the accumulated phase of the Lax eigenvector through Eq.~\eqref{theta_beta-dot}, 
$
\Delta\theta_\alpha=-\Phi(x)-\frac{\pi}{2}
$. 
Substituting this phase and the half-turn transformation of the Lax eigenvectors into Eq.~\eqref{eq:gate_spectral} yields
\begin{equation}
U_k(\tau)=i\sigma_z
\left[
\cos\Phi(x)\,\mathbb I
-i\sin\Phi(x)\frac{L_k(0)}{L_0}
\right].
\end{equation}
Thus, the shortest increasing half-turn implementing the exact operator $\hat{G}_Z=-i \hat{\sigma}_z$ corresponds to $\Phi(x)=\pi$. 
The globally minimum gate time is
\begin{equation}
\label{eq:Z_optimum}
T_{\min}(-i \hat{\sigma}_z)=\tau(x_*),
\qquad \Phi(x_*)=\pi.
\end{equation}
The optimal $-i\hat{\sigma}_z$ gate is thus realized by half of a shortest phase-closed rotating cycle, traversed in the increasing-$\gamma$ direction (see Supplementary Materials~\cite{Supplement} for details). 
At $k=\pi/2$, the control ellipse becomes a circle, $E_+=E_-=J_0$ and $K=0$. Eq.~\eqref{eq:Z_optimum} then gives $x_*=4J_0^2/3$ and 
\begin{equation}
T_{\min}(-i \hat{\sigma}_z)
=
\frac{\pi\sqrt{3}}{2J_0}.
\end{equation}

The equation for $x_*$ has a unique solution. As proved in the Supplementary Materials~\cite{Supplement}, the corresponding half-turn is faster than all other 
rotating solutions, establishing global optimality.

Importantly, every sub-arc of this optimal trajectory must also be globally time-optimal for its own endpoint gate. Thus, keeping $x=x_*(k)$ and varying the initial and final angles
\begin{equation}
\gamma_0=a,\qquad \gamma_T=b,\qquad
a\leq b\leq a+\pi,
\end{equation}
generates a continuous two-parameter family of globally time-optimal gates, including $\hat{G}_Z=-i \hat{\sigma}_z$ itself. 

Two other optimal gate families arise from the stationary solutions $J_1=\pm J_2=J_0/\sqrt{2}$. These correspond to the orthogonal Bloch-sphere axes
$\hat{\Sigma}_\pm$
with constant Hamiltonians $\hat{H}_+=E_+ \hat{\Sigma}_+$ and $\hat{H}_-=E_- \hat{\Sigma}_-$. Writing $D=\max(E_+,E_-)$ and $d=\min(E_+,E_-)$, and denoting the corresponding operators by $\hat{\Sigma}_D$ and $\hat{\Sigma}_d$, respectively, we obtain 
\begin{equation}
\label{eq:axesproof}
\begin{aligned}
T_{\min}(e^{-i\theta \hat{\Sigma}_D})
&=\frac{\theta}{D},
&&0\leq\theta\leq\pi,\\
T_{\min}(e^{-i\theta \hat{\Sigma}_d})
&=\frac{\theta}{d},
&&0\leq\theta\leq\frac{\pi}{2}.
\end{aligned}
\end{equation}
These results follow from the maximum available Hamiltonian norm and a bound on the Bloch-sphere rotation rate, respectively. Both bounds are saturated by the constant-coupling protocols (see Supplementary Materials~\cite{Supplement}, Section VII). At $k=\pi/2$, every constant-coupling configuration is stationary and generates a globally time-optimal rotation about its corresponding equatorial axis.

The results above thus establish global optimality for the two-parameter family associated with the $-i \hat{\sigma}_z$ gate and the two single-parameter families~\eqref{eq:axesproof}. 
The remaining Jacobi-equation extremals also generate explicit gates, but a complete classification of their globally optimal portions requires determining the corresponding Maxwell and conjugate points, with a possibility of constructively building all $\SU$ group elements with certifiable global optimality~\cite{BoscainRossi2008,BeschastnyiSachkov2016,StepanovPodobryaev2024,Sachkov2023}.

\section{Discussion and conclusions}\label{sec:Discussion}

In summary, we have developed an approach to compute the fastest time-periodic control protocols in spatially periodic lattices with a quadratic constraint on the couplings. Our technique makes time-optimal control of such driven periodic lattices not only feasible, but also analytically tractable, revealing efficient and sometimes counter-intuitive ways to transfer the excitations or implement quantum logic gates. As an instructive application of our technique, we classified all time-optimal solutions of the driven Su-Schrieffer-Heeger lattice, mapping them onto the stationary, rotating, librating, and separatrix solutions of the effective nonlinear pendulum equation. While time optimality of the Bloch mode evolution is achieved for almost trivial constant-coupling protocols, other nontrivial solutions are central to the implementation of time-periodic optimal gates.

The designed pumping protocols can be visualized as loops on the generalized Bloch sphere. Some of these loops involve $\pi$ phase accumulation per driving period, while the corresponding time-evolution paths $\hat{U}_k(t)$ form non-contractible loops in the projective unitary group $\SU/\mathbb{Z}_2$. 
%
They also exhibit nontrivial Floquet quasienergy winding, 
giving rise to the quantized transport 
for suitably sewn Floquet bands. 
This suggests that at least some of time-optimal protocols have topological origin despite markedly non-adiabatic dynamics.

At the same time, our results reveal that the control protocols with the shortest possible duration do not necessarily maximize the transport quantified by the parameter $\zeta=Q/(J_0\,T)$. Some of the protocols transfer only fractional charge and some of the controls do not lead to transport at all.

Our results demonstrate the application of quantum optimal control theory to the periodic, effectively infinite, quantum systems, which were previously challenging to treat. This enables time-optimal manipulation of periodic lattices, such as arrays of cold atoms, trapped ions or large-scale arrays of superconducting qubits with a prospect to boost the speed of quantum algorithms.

\section*{Acknowledgments}
Theoretical models for optimal control were supported by the Russian Science Foundation, grant No.~26-42-10007. Analysis of topological Floquet invariant was supported by Priority 2030 Academic Leadership Program. Derivation of time-optimal gates was supported by the Ministry of Science and Higher Education of the Russian Federation (Project No.~FSER-2025-0012).

\section*{Data availability}

The data that support the findings of this study are available within the article main text and Supplementary Materials~\cite{Supplement}. Other supporting data are available from the authors upon reasonable request.


\bibliography{ref.bib}

\end{document}


\title{Supplementary Materials: \\ Time-optimal control of periodic quantum systems}

\author{Anna Makarevich}
\email{These authors have equally contributed to this work}
\affiliation{\ITMO}

\author{Maxim Mazanov}
\email{These authors have equally contributed to this work}
\affiliation{\ITMO}

\author{Andrei A. Stepanenko}
\affiliation{London Institute for Mathematical Sciences, Royal Institution, London, UK}
\affiliation{\ITMO}

\author{Maxim A. Gorlach}
\email{m.gorlach@metalab.ifmo.ru}
\affiliation{\ITMO}

\maketitle

\onecolumngrid

\setcounter{equation}{0}
\setcounter{figure}{0}
\setcounter{table}{0}
\setcounter{page}{1}
\setcounter{section}{0}
\makeatletter
\renewcommand{\theequation}{S\arabic{equation}}
\renewcommand{\thefigure}{S\arabic{figure}}

\tableofcontents

\section{I. Simplification of the problem due to the translational invariance of the system}

We consider time-dependent system invariant under translation at all moments of time:
 \begin{equation}
 	\hat T \hat H \hat T^\dagger = \hat H,
 \end{equation}
 where $\hat T$ is a unitary translation operator and $\hat{H}$ is the Hamiltonian. We introduce the set of matrices $\hat A_n$ satisfying the conditions
 \begin{equation}
 	\hat T \hat A_n \hat T^\dagger = \hat A_n,
 \end{equation}
 \begin{equation}
 	\operatorname{Tr}\hat A_n^2 = 1, \qquad \operatorname{Tr}\big(\hat A_m \hat A_n\big) = \delta_{mn}, \qquad \hat A_n \in \mathscr A.
 \end{equation}
 The Hamiltonian is composed of the matrices from $\mathcal A$ subspace: $\hat H \in \mathscr A$. It is straightforward to check that the commutator of the chosen matrices satisfies the condition of translational symmetry:
 \begin{equation}
 	\hat C_{mn} = i[\hat A_m, \hat A_n],
 \end{equation}
 \begin{equation}
 	\hat T\, \hat C_{mn}\, \hat T^\dagger
 	= i\Big(\hat T\hat A_m\hat T^\dagger\,\hat T\hat A_n\hat T^\dagger - \hat T\hat A_n\hat T^\dagger\,\hat T\hat A_m\hat T^\dagger\Big)
 	\stackrel{(2)}{=} i\big(\hat A_m\hat A_n - \hat A_n\hat A_m\big) = \hat C_{mn},
 \end{equation}
 i.e., $\hat C_{mn} \in \mathscr A$, and the set of periodic matrices forms a closed algebra.  The Lax operator satisfies quantum brachistochrone equation.
 \begin{equation}
 	\partial_t \hat L = i[\hat L, \hat H].
 \end{equation}
The Lax operator can be represented as a sum of the translation‑invariant part and the part that is not invariant under translation: 
 \begin{equation}
 	\label{eq:Lax_n_a}
 	\hat L = \hat L^A + \hat L^N, \qquad \hat L^A \in \mathscr A, \qquad \hat L^N \in \mathscr B, \qquad \operatorname{Tr}\big(\hat L^N \hat A_n\big) = 0 \quad \forall n.
 \end{equation}
Accordingly, $[\hat{L},\hat{H}]=[\hat{L}^A,\hat{H}]+[\hat{L}^N,\hat{H}]$. It is straightforward to check that the first commutator satisfies the translational invariance:
 \begin{equation}
 	\hat T\, i[\hat L^A,\hat H]\, \hat T^\dagger
 	= i\Big(\hat T\hat L^A\hat T^\dagger\,\hat T\hat H\hat T^\dagger - \hat T\hat H\hat T^\dagger\,\hat T\hat L^A\hat T^\dagger\Big)
 	\stackrel{(1),(2)}{=} i\big[\hat L^A,\hat H\big]
 \end{equation}
and hence
 \begin{equation}
 	\label{eq:com_l_h}
 	i[\hat L^A,\hat H] \in \mathscr A.
 \end{equation}
In the same way, we show that 
 \begin{equation}
 	\label{eq:com_a_h}
 	i[\hat A_n,\hat H] \in \mathscr A \qquad \forall n.
 \end{equation}
Next we examine the commutator $i\,[\hat{L}^N,\hat{H}]$ projecting it on one of $\hat{A}_n$ matrices:
 \begin{equation}
 \label{eq:tr_l_h}
 	\operatorname{Tr}\Big(\hat A_n\, i[\hat L^N,\hat H]\Big)
 	= -\operatorname{Tr}\Big(\hat L^N\, i[\hat A_n,\hat H]\Big).
 \end{equation}
The commutator $i\,[\hat{A}_n,\hat{H}]$ belongs to $\mathscr A$ subspace, while $\hat{L}^N$ is by definition outside of it. This yields
 \begin{equation}
 	\operatorname{Tr}\Big(\hat A_n\, i[\hat L^N,\hat H]\Big) = 0 \qquad \forall n
 \end{equation}
We substitute Eq.~\eqref{eq:Lax_n_a} into the Lax equation:
 \begin{equation}
 	\partial_t \hat L^A + \partial_t \hat L^N = i[\hat L^A,\hat H] + i[\hat L^N,\hat H].
 \end{equation}
Projecting left- and right-hand sides onto the set of $\hat{A}_n$ matrices, we recover
\begin{equation}
 	\ \partial_t \hat L^A = i\,[\hat L^A,\hat H]\ .
 \end{equation}
Hence, the part non-invariant under translation satisfies the equation
\begin{equation}\label{eq:nQBE}
\ \partial_t \hat L^N = i\,[\hat L^N,\hat H]\ .
\end{equation}
This analysis demonstrates that the dynamics of the part $\hat{L}^A$ respecting the translation symmetry is entirely decoupled from $\hat{L}^N$ dynamics. Note that the above analysis is general and applies to the other types of symmetries as well, e.g. generalized chiral symmetry of the Hamiltonian. Furthermore, such decoupling is a general property of the system and does not depend on the initial state. However, besides the quantum brachistochrone equation one needs to solve the evolution equation for the density matrix. Further analysis largely depends on whether the initial state is consistent with the translational symmetry.

\subsection{A. Translationally invariant initial state}
 
We assume that the initial state is a Bloch wave function, i.e.
 \begin{equation}
 	\hat T|\psi_k(0)\rangle
 	=
 	e^{ik}|\psi_k(0)\rangle .
 \end{equation}
The density matrix is translationally invariant:
 \begin{equation}
 	\begin{aligned}
 		\hat T\hat\rho_k(0)\hat T^\dagger
 		&=
 		\hat T|\psi_k(0)\rangle
 		\langle\psi_k(0)|\hat T^\dagger =
 		e^{ik}|\psi_k(0)\rangle
 		\langle\psi_k(0)|e^{-ik} =
 		\hat\rho_k(0),
 	\end{aligned}
 \end{equation}
 where
 \begin{equation}
 	\hat\rho_k(0)
 	=
 	|\psi_k(0)\rangle\langle\psi_k(0)|.
 \end{equation}
 The evolution of the density matrix obeys von Neumann equation
 \begin{equation}
 	\partial_t\hat\rho_k(t)
 	=-i\,[\hat H(t),\hat\rho_k(t)].
 \end{equation}
 Since the Hamiltonian is translationally invariant at every time,
 \begin{equation}
 	\hat T\hat H(t)\hat T^\dagger=\hat H(t),
 \end{equation}
 the translated density matrix  satisfies the same equation of motion:
 \begin{equation}
 	\hat\rho'_k(t)
 	=
 	\hat T\hat\rho_k(t)\hat T^\dagger
 \end{equation}
 \begin{equation}
 	\partial_t\hat\rho'_k(t)
 	=
 	-i[\hat H(t),\hat\rho'_k(t)].
 \end{equation}
 Since
 $\hat\rho'_k(0)=\hat\rho_k(0)$, the uniqueness of the solution to the evolution equation guarantees that
 \begin{equation}
 	\hat T\hat\rho_k(t)\hat T^\dagger
 		=
 		\hat\rho_k(t)
 \end{equation}
 at all moments of time $t$. Thus, the density matrix remains in the
 translationally invariant operator subspace, $\hat{\rho}_k(t)\in\mathscr A$.
 
 Consequently, if the Lax operator is decomposed as
 \begin{equation}
 	\hat L(t)=\hat L^A(t)+\hat L^N(t),
 	\qquad
 	\hat L^A(t)\in\mathscr A,
 	\qquad
 	\hat L^N(t)\in\mathscr B,
 \end{equation}
 then
 \begin{equation}
 	\operatorname{Tr}
 	\left[
 	\hat\rho_k(t)\hat L^N(t)
 	\right]
 	=0.
 \end{equation}
Hence, Eq.~\eqref{eq:nQBE} does not need to be solved, and the entire dynamics of interest happens in the translationally invariant sector $\mathscr A$ of the Hilbert space.

This symmetry which substantially reduces the dimensionality of the problem, making the problem of time-optimal control of spatially periodic quantum system analytically tractable. The main text of the paper explores precisely this option.

\subsection{B. Initial state breaking the translational invariance}

An alternative scenario is the initial state $\hat{\rho}(0)$ which explicitly breaks the translational invariance. In such case, by projecting $\hat{\rho}(0)$ onto $\hat{A}_n\in\mathscr A$ and $\hat{B}_n\in \mathscr B$, we can decompose
\begin{equation*}
\hat{\rho}(0)=\hat{\rho}^A(0)+\hat{\rho}^B(0)\:,
\end{equation*}
where $\hat{\rho}^A(0)\in\mathscr A$ and $\hat{\rho}^B(0)\in\mathscr B$. Von Neumann equation takes the form
\begin{equation}
\partial_t\hat{\rho}^A+\partial_t\hat{\rho}^B=-i[\hat{H},\hat{\rho}^A]-i[\hat{H},\hat{\rho}^B]\:.
\end{equation}
Similarly to the above analysis, the projection of the commutator $[\hat{H},\hat{\rho}^B]$ onto any $\hat{A}_n$ matrix is zero. Therefore, the dynamics of $\hat{\rho}^A$ decouples:
\begin{equation}
\partial_t\hat{\rho}^A=-i[\hat{H},\hat{\rho}^A],
\end{equation}
while $\hat{\rho}^B$ matrix evolves independently via
\begin{equation}
\partial_t\hat{\rho}^B=-i[\hat{H},\hat{\rho}^B].
\end{equation}
This provides a practical recipe to compute the evolution of the arbitrary initial state under the translationally invariant Hamiltonian:
\begin{enumerate}
\item Project the initial and final density matrix onto $\mathscr A$ and $\mathscr B$ subspaces obtaining $\hat{\rho}^A(0)$ and $\hat{\rho}^B(0)$.

\item Solve the periodic optimal control problem with the initial and boundary conditions corresponding to $\hat{\rho}^A(0)$ and $\hat{\rho}^A(\tau)$ density matrices. In this part, the translational invariance of the system is explicitly exploited. From the obtained solution, determine the time evolution of the Hamiltonian $\hat{H}(t)$.

\item With the obtained $\hat{H}(t)$ compute the evolution of the residual density matrix $\hat{\rho}^B$ with the given initial condition $\hat{\rho}^B(0)$. Check that the full density matrix arrives to the desired final state. 
If this is not the case, the candidate protocol obtained from the translationally invariant reduced problem fails to solve the full transfer problem; other admissible control protocols may still exist. 
\end{enumerate}

Thus, even if the initial state breaks the translational invariance, the solution to this problem still has a moderate complexity.

\section{II. SSH lattice with even number of sites} 

To complement the analysis in the main text, in this section we study a finite Su-Schrieffer-Heeger lattice with the even number of sites $N\gg 1$.
We introduce the coupling matrices 
\begin{eqnarray}
    && \hat{A}_1 = \frac{1}{\sqrt{N}} \sum_{n=1}^{N/2} \left(| 2n-1 \rangle \langle 2n | + | 2n \rangle \langle 2n-1 | \right)
    ,\\
    && \hat{A}_2 = \frac{1}{\sqrt{N-2}} \sum_{n=1}^{N/2-1} \left(| 2n \rangle \langle 2n+1 | + | 2n+1 \rangle \langle 2n |\right)
    , 
\end{eqnarray}
which form an orthogonal set satisfying $\operatorname{Tr}( \hat{A}_{1,2}) = 0$, $\operatorname{Tr}( \hat{A}_{1,2}^2 ) = 1$, $\operatorname{Tr}( \hat{A}_{1} \hat{A}_{2}  ) = 0$.
The SSH Hamiltonian takes the form 
\begin{equation}
    \hat{H} 
    = 
    J_1(t)\, \hat{A}_1\,\sqrt{N} + 
    J_2(t)\, \hat{A}_2\,\sqrt{N-2} 
    . 
\end{equation}
Then, the couplings can be calculated from the Hamiltonian as 
\begin{eqnarray}
\label{JfromH}
&&J_{1} = \frac{ \operatorname{Tr}(\hat{H} \hat{A}_{1}) }{ \sqrt{N} } = \frac{ \operatorname{Tr}(\hat{L} \hat{A}_{1}) }{ \sqrt{N} } , \\ 
&&J_{2} = \frac{ \operatorname{Tr}(\hat{H} \hat{A}_{2}) }{ \sqrt{N-2} } = \frac{ \operatorname{Tr}(\hat{L} \hat{A}_{2}) }{ \sqrt{N-2} }
.
\end{eqnarray} 
Next we use the form of the Lax operator $\hat L = L_0 (|\alpha\rangle \langle\alpha|-|\beta\rangle \langle\beta| )$:  
\begin{align}
	J_1(t) &= \frac{ \operatorname{Tr}(\hat{L} \hat{A}_{1}) }{ \sqrt{N} } = \frac{ L_0 }{ N }\, \operatorname{Tr}\Big\{ (|\alpha\rangle \langle\alpha|-|\beta\rangle \langle\beta| )\sum_{n=1}^{N/2}(|2n-1\rangle \langle2n|+|2n\rangle \langle2n-1|)\Big\}\notag 
    \\
    &=\frac{2L_0}{N}\sum_{n=1}^{N/2}\Re{\alpha_{2n-1}\alpha^*_{2n} - \beta_{2n-1}\beta^*_{2n}} \notag
    \\
    &= \frac{2L_0}{N}\,\sum_{n=1}^{N/2}\Re{\alpha_1 e^{ik(n-1)}\alpha^*_2 e^{-ik(n-1)} - \beta_1 e^{ik(n-1)}\beta^*_2 e^{-ik(n-1)}},
\end{align}
or finally
\begin{equation}
\label{eq:J_1(t)}
	J_1(t) =L_0 \Re{\alpha_1\alpha^*_2 - \beta_1\beta^*_2}.
\end{equation}
The expression for the $J_2$ coupling is transformed in the same way
\begin{align}
\label{eq:J_2(t)}
	J_2(t) &= \frac{2L_0}{N-2}\sum_{n}^{N/2 -1}\Re{\alpha^*_{2n}\alpha_{2n+1} - \beta^*_{2n}\beta_{2n+1}}\notag
    \\
	&= \frac{2L_0}{N-2}\sum_{n}^{N/2 -1}\Re{\alpha_1 e^{ikn} \alpha^*_2 e^{-ik(n-1)} - \beta_1 e^{ikn}\beta^*_2 e^{-ik(n-1)}} = L_0 \Re{(\alpha_1\alpha^*_2 - \beta_1\beta^*_2)e^{ik}}.
\end{align}
We recover the same expressions for the couplings $J_1$ and $J_2$ as in the main text, so that the parity of $N$ does not affect the result. From now on, all dynamics of interest is expressed via the two vectors: $(\alpha_1,\alpha_2)^T$ and $(\beta_1,\beta_2)^T$.

\section{III. Ansatz for $\ket{\alpha}$ and $\ket{\beta}$ vectors} 

In this section, we derive the ansatz for the two-component vectors $\ket{\alpha}$ and $\ket{\beta}$ of a periodic SSH lattice. This ansatz is used in the main text to compute the evolution of the coupling constants.

We introduce a complex variable
\begin{equation}
z=\alpha_1 \alpha_2^*-\beta_1 \beta_2^*.
\end{equation}
Using Eqs.~\eqref{eq:J_1(t)},\eqref{eq:J_2(t)}, we can express
\begin{gather}
J_1=L_0\,z'\:,\\
J_2=L_0\,z'\,\cos k-L_0\,z''\,\sin k\:,
\end{gather}
where $z'$ and $z''$ stand for the real and imaginary parts of $z$. Inverting this linear system, we recover for $k\not=n\pi$
 \begin{equation}\label{eq:z_f}
 z = i\,\frac{J_1\,e^{-ik}-J_2}{L_0\,\sin k}\:.
 \end{equation}
The vectors $\ket{\alpha}$ and $\ket{\beta}$ evolve according to the Schr{\"o}dinger equation
\begin{gather}
i\dot{\alpha}_1=(J_1+J_2\,e^{-ik})\,\alpha_2\:,\\
i\dot{\alpha}_2=(J_1+J_2\,e^{ik})\,\alpha_1
\end{gather}
with the same equations valid for $\beta_{1,2}$ components. Next we differentiate $z$ with respect to time:
 \begin{equation}
 	\begin{aligned}
 		\frac{dz}{dt} &= \dot{\alpha_2^*}\alpha_1 + \alpha_2^*\dot{\alpha_1} - \dot{\beta_2^*}\beta_1 - \beta_2^*\dot{\beta_1} =\\
 		&= i(J_1 + J_2 e^{-ik})|\alpha_1|^2 - i(J_1 + J_2 e^{-ik})|\alpha_2|^2 -\\
 		&\quad - i(J_1 + J_2 e^{-ik})|\beta_1|^2 + i(J_1 + J_2 e^{-ik})|\beta_2|^2 = \\
 		&= i(J_1 + J_2 e^{-ik})[|\alpha_1|^2 - |\alpha_2|^2 - |\beta_1|^2 + |\beta_2|^2]\:.
 	\end{aligned}
 \end{equation}
 
We introduce a real quantity
 \begin{equation}
 	\Delta = |\alpha_1|^2 - |\alpha_2|^2 - |\beta_1|^2 + |\beta_2|^2,
 \end{equation}
so that 
\begin{equation}\label{eq:zevol}
\dot{z}=i(J_1+J_2\,e^{-ik})\,\Delta\:.
\end{equation}
By differentiating the expression for $\Delta$, we derive the equations:
 \begin{align}
 	\frac{d}{dt} |\alpha_1|^2 &= \dot{\alpha}_1 \alpha_1^* + \alpha_1 \dot{\alpha}_1^* = -i (J_1 + J_2 e^{-ik}) \alpha_2 \alpha_1^* + i (J_1 + J_2 e^{ik}) \alpha_2^* \alpha_1, \\
 	\frac{d}{dt} |\alpha_2|^2 &= \dot{\alpha}_2 \alpha_2^* + \alpha_2 \dot{\alpha}_2^* = -i (J_1 + J_2 e^{ik}) \alpha_2^* \alpha_1 + i (J_1 + J_2 e^{-ik}) \alpha_2 \alpha_1^*.
 \end{align}
 Subtracting the two, and repeating the same calculation for the $\beta$-components, we obtain
 \begin{align}
 	\frac{d}{dt} \bigl[|\alpha_1|^2 - |\alpha_2|^2\bigr] &= -2i (J_1 + J_2 e^{-ik}) \alpha_2 \alpha_1^* + 2i (J_1 + J_2 e^{ik}) \alpha_2^* \alpha_1, \\
 	\frac{d}{dt} \bigl[|\beta_1|^2 - |\beta_2|^2\bigr] &= -2i (J_1 + J_2 e^{-ik}) \beta_2 \beta_1^* + 2i (J_1 + J_2 e^{ik}) \beta_2^* \beta_1.
 \end{align}
 Combining these two results, we recover the evolution of $\Delta$ in the form
 \begin{equation}
 	\begin{aligned}
 		\frac{d\Delta}{dt} &= -2i (J_1 + J_2 e^{-ik}) (\alpha_2 \alpha_1^* - \beta_2 \beta_1^*) + 2i (J_1 + J_2 e^{ik}) (\alpha_2^* \alpha_1 - \beta_2^* \beta_1) =\\
 		&= -2i (J_1 + J_2 e^{-ik}) z^* + 2i (J_1 + J_2 e^{ik}) z =\\
 		&= 2i (J_1 + J_2 \cos k) (z - z^*) - 2J_2 \sin k (z^* + z) =\\
 		&= -4 (J_1 + J_2 \cos k) z'' - 4J_2 \sin k \cdot z'.
 	\end{aligned}		
 \end{equation}
 Multiplying both sides by $L_0\sin k$ and substituting $z'$ and $z''$ from Eq.~\eqref{eq:z_f}, the right-hand side simplifies considerably:
 \begin{equation}
 	\begin{aligned}
 		L_0 \sin k \cdot \frac{d\Delta}{dt} &= -4 (J_1 + J_2 \cos k) L_0 \sin k \cdot z'' - 4J_2 \sin^2 k \cdot L_0 z' =\\
 		&= -4 (J_1 + J_2 \cos k) (J_1 \cos k - J_2) - 4J_1 J_2 \sin^2 k =\\
 		&= -4 \bigl\{ J_1^2 \cos k - J_1 J_2 + J_1 J_2 \cos^2 k - J_2^2 \cos k + J_1 J_2 \sin^2 k \bigr\} =\\
 		&= -4 \cos k \cdot (J_1^2 - J_2^2).
 	\end{aligned}
 \end{equation}
We introduce the quantity 
\begin{equation}\label{eq:Omegadef}
 \Omega = -L_0\sin k\,\Delta\:.   
\end{equation}
Taking this definition into account, the above equation yields
\begin{equation}\label{eq:Omegat}
\dot{\Omega}=4\,\cos k\,\left(J_1^2-J_2^2\right)\:,
\end{equation}
while the expression for $\Delta$ is written compactly as
 \begin{equation}\label{eq:Omega}
 	|\alpha_1|^2 - |\alpha_2|^2 - |\beta_1|^2 + |\beta_2|^2 = -\frac{\Omega}{L_0\sin k}.
 \end{equation}
 
 Using the normalization conditions $\langle\alpha|\alpha\rangle = \langle\beta|\beta\rangle =1$, $\langle\alpha|\beta\rangle =0$ together with Eq.~\eqref{eq:z_f}, we can now determine the ratio of the two components of the Lax eigenvector $\alpha_1$ and $\alpha_2$. Indeed, from the normalization condition we have
 \begin{equation}
 	|\alpha_1|^2 = 1 - |\alpha_2|^2 \qquad |\beta_2|^2 = 1 - |\beta_1|^2.
 \end{equation}
Then Eq.~\eqref{eq:Omega} yields
 \begin{equation}
 	1 - 2|\alpha_2|^2 + 1 - 2|\beta_1|^2 = -\frac{\Omega}{L_0\sin k} \implies |\alpha_2|^2 + |\beta_1|^2 = 1 + \frac{\Omega}{2L_0\sin k}\:.
 \end{equation}

Next, orthogonality of $\ket{\alpha}$ and $\ket{\beta}$ vectors yields
\begin{equation}
\alpha_1\,\beta_1^*+\alpha_2\,\beta_2^*=0\:.
\end{equation}
Therefore,
\begin{equation*}
z\alpha_2=\alpha_1\,|\alpha_2|^2-\beta_1\,\beta_2^*\,\alpha_2=\alpha_1\,(|\alpha_2|^2+|\beta_1|^2)=\alpha_1\,\left(1+\frac{\Omega}{2L_0\,\sin k}\right)\:.
\end{equation*}
Combining this with Eq.~\eqref{eq:z_f}, we recover the ratio
\begin{equation}\label{eq:AlphaRatio}
\frac{\alpha_2}{\alpha_1} = i\,\frac{L_0\sin k + \Omega/2}{J_2 - J_1 e^{-ik}}.
\end{equation}
Since $\beta_2/\beta_1=-(\alpha_1/\alpha_2)^*$, we also obtain
 \begin{equation}\label{eq:BetaRatio}
 	 \quad \frac{\beta_2}{\beta_1} = -i\,\frac{J_2-J_1\,e^{ik}}{L_0\,\sin k+\Omega/2}.
 \end{equation} 
Equations~\eqref{eq:AlphaRatio}-\eqref{eq:BetaRatio} suggest the following ansatz for the Lax eigenvectors:
 \begin{eqnarray}
 	\label{alpha_SSH}
 	&& | \alpha \rangle = C e^{i \theta_\alpha} \left\{ J_2 - J_1 e^{-i k} ,\, i (L_0 \sin{k} + \Omega/2) \right\} 
 	, \\
 	\label{beta_SSH}
 	&& | \beta \rangle = C e^{i \theta_\beta} \left\{ i (L_0 \sin{k} + \Omega/2) ,\, J_2 - J_1 e^{i k} \right\}
 	, 
 \end{eqnarray}
where $\theta_\alpha$ and $\theta_\beta$ denote the global phases of the respective eigenvectors and $C$ is the normalization constant. 

To compute the normalization constant $C$, we return to the relation
 \begin{equation}
 	\alpha^*_2\alpha_1 - \beta^*_2\beta_1 = i\,\frac{J_1\,e^{-ik}-J_2}{L_0\,\sin k}
 \end{equation} 
 and substitute the ansatz above into it, which yields
 \begin{equation}
 	-2 i\, C^2 \left(L_0\sin k +\frac{\Omega}{2}\right)(J_2 - J_1 e^{-ik}) = i\, \frac{J_2 - J_1 e^{-ik}}{L_0\sin k}.
 \end{equation}
 Solving this equation for $C^2$, we obtain
 \begin{equation}
 	\label{C_SSH}
 	C^{-2} = 2 (L_0 \sin{k})^2 + L_0 \Omega \sin{k}.
 \end{equation}

Inspecting Eqs.~\eqref{alpha_SSH},\eqref{beta_SSH}, we immediately recover the connection between $\ket{\alpha}$ and $\ket{\beta}$ vectors given by
\begin{equation}\label{eq:BetaExpr}
\ket{\beta}=-i\,e^{i\theta_0}\,\hat{\sigma}_y\,\ket{\alpha^*}\:,
\end{equation}
where $\theta_0=\theta_\alpha+\theta_\beta$ (the relation also follows from traceless two-level Hamiltonian symmetry, \(\hat{\sigma}_y \hat{H}^*\hat{\sigma}_y = - \hat{H}\)). Note that $\theta_0$ parameter is constant in time, which is guaranteed by the generalized chiral symmetry of the Bloch Hamiltonian. Bloch Hamiltonian of the lattice reads
\begin{equation}
\hat{H}(k)=\begin{pmatrix}
0 & J_1+J_2\,e^{-ik}\\
J_1+J_2\,e^{ik} & 0
\end{pmatrix}
=d_x\,\sigma_x+d_y\,\sigma_y\:,
\end{equation}
where $d_x=J_1+J_2\,\cos k$ and $d_y=J_2\,\sin k$. With such Bloch Hamiltonian, it is straightforward to verify that if $\ket{\alpha}$ is the solution to the time-dependent Schr{\"o}dinger equation
\begin{equation}
i\,\partial_t\ket{\alpha}=\hat{H}(k) \ket{\alpha}\:,
\end{equation}
then the vector $\sigma_y\,\ket{\alpha^*}$ is also the solution. This solution can be multiplied by the arbitrary constant phase, which yields Eq.~\eqref{eq:BetaExpr}.

Thus, the dynamics of the Lax eigenvectors $\ket{\alpha}$ and $\ket{\beta}$, and consequently the wave function $\ket{\psi}=(\ket{\alpha}+\ket{\beta})/\sqrt{2}$ is uniquely linked to the three dynamical variables: $J_1(t)$, $J_2(t)$ and $\Omega(t)$.

By taking Eq.~\eqref{eq:zevol}, using the definitions Eqs.~\eqref{eq:z_f},\eqref{eq:Omegadef} and separating real and imaginary parts, we recover
\begin{gather}
\dot{J}_1=-\Omega\,J_2\:,\\
\dot{J}_2=\Omega\,J_1\:.
\end{gather}
Together with Eq.~\eqref{eq:Omegat}, this defines the governing equations for the optimally controlled SSH lattice.

The evolution of the phase $\theta_\alpha$ is derived from the Schr{\"o}dinger equation after substituting the explicit form of the vector
$\ket{\alpha}$, Eq.~\eqref{alpha_SSH}.
\begin{equation}
		i\,\left(\frac{\dot{C}}{C} + i\, \dot{\theta}_\alpha\right) \left( L_0 \sin{k} + \frac{\Omega}{2}\right) +i\, \frac{\dot{\Omega}}{2} 
		= -i\, (J_1 + J_2 e^{+i k}) (J_2 - J_1 e^{-i k})\:.
\end{equation}
On the other hand, 
\begin{equation}
	\dot{C}/{C} = \frac{d(C^{-2})/dt}{- 2 C^{-2}} = - \frac{\dot{\Omega}}{4 (L_0 \sin{k} + \frac{\Omega}{2})}\:, 
\end{equation}
which allows us to rewrite the equation for the phase in a simpler form
\begin{equation}
	i\, \frac{\dot{\Omega}}{4} - \dot{\theta}_\alpha \left( L_0 \sin{k} + \frac{\Omega}{2}\right)
	+ i\, (J_1 + J_2 e^{+i k}) (J_2 - J_1 e^{-i k}) = 
	0\:.
\end{equation}
When expanding, we obtain that the imaginary part identically vanishes, while the real part yields an expression for the derivative of the phase. We finally obtain
\begin{equation}
	\label{theta_beta-dot}
	\dot{\theta}_\alpha(t)
	= -\frac{2 J_0^2 \sin{k}}{2 L_0 \sin k + \Omega(t)}\:. 
\end{equation}

\section{IV. Non-adiabaticity}

To analyze the adiabaticity of the dynamics, we note that the Hamiltonian 
$\hat{H}(t)$ possesses at each instant $t$ a complete set of instantaneous 
eigenstates $|\psi_n(t)\rangle$ with eigenenergies $E_n(t)$:
\begin{equation}
    \hat{H}(t)|\psi_n(t)\rangle = E_n(t)|\psi_n(t)\rangle, \label{eq:inst_eigen}
\end{equation}
with the orthonormality condition 
$\langle \psi_m(t)|\psi_n(t)\rangle = \delta_{mn}$.
The time-dependent state vector is expanded in this basis as
\begin{equation}
    |\psi(t)\rangle = \sum_n c_n(t) \exp\!\left(-i\int_0^t E_n(t')\,dt'\right) |\psi_n(t)\rangle, \label{eq:expansion}
\end{equation}
where $c_n(t)$ are the expansion coefficients.
Substituting Eq.~\eqref{eq:expansion} into the Schrödinger equation 
$i\partial_t|\psi\rangle = \hat{H}|\psi\rangle$ yields the standard 
system of equations for the coefficients:
\begin{equation}
    \dot{c}_m = -c_m\langle\psi_m|\dot{\psi}_m\rangle 
    - \sum_{n \neq m} c_n \langle\psi_m|\dot{\psi}_n\rangle e^{i(\theta_n-\theta_m)}, \label{eq:cm_dot}
\end{equation}
where the dynamical phases are 
$\theta_n - \theta_m =  \int_{0}^{t} [E_m(t')-E_n(t')]\,dt'$.
The first term in Eq.~\eqref{eq:cm_dot} is a geometric (Berry) phase, 
while the second term $\langle \psi_m|\dot{\psi}_n\rangle$ describes non-adiabatic transitions between 
different instantaneous eigenstates.

Taking time derivative from Eq.~\eqref{eq:inst_eigen}, we obtain
\begin{equation}
    \dot{\hat{H}}|\psi_n\rangle + \hat{H}|\dot{\psi}_n\rangle 
    = \dot{E}_n|\psi_n\rangle + E_n|\dot{\psi}_n\rangle.
\end{equation}
Multiplying from the left by $\langle \psi_m|$ with $m \neq n$ and using 
orthonormality, we find the key relation
\begin{align}
    \langle \psi_m|\dot{\hat{H}}|\psi_n\rangle 
    = (E_n - E_m)\langle \psi_m|\dot{\psi}_n\rangle. \label{eq:matrix_element}
\end{align}

The adiabatic approximation consists of neglecting the second term in the 
equation for $\dot{c}_m$, Eq.~\eqref{eq:cm_dot}, which requires the matrix 
elements $\langle \psi_m|\dot{\psi}_n\rangle$ to be small. Using 
Eq.~\eqref{eq:matrix_element}, this condition reads
\begin{align}
    \left|\langle \psi_m|\dot{\psi}_n\rangle\right| 
    = \frac{|\langle \psi_m|\dot{\hat{H}}|\psi_n\rangle|}{|E_n - E_m|} 
    \ll \omega_{nm},
\end{align}
where $\omega_{nm} = |E_n - E_m|$ is a characteristic transition frequency between 
the two states. We thus arrive at the adiabatic criterion of the form
\begin{align}
    \eta = \left| 
    \frac{\langle \psi_m|\dot{\hat{H}}|\psi_n\rangle}
    {(E_n - E_m)^2} \right| \ll 1,
    \label{eq:adiabatic_param}
\end{align}
that is, the Hamiltonian must vary slowly compared to the characteristic transition frequency $\omega_{nm}$.

\section{V. Separatrix, higher-winding rotating and librating solutions}

\subsection{Separatrix solution}

\begin{figure*}[ht!]
    \centering
    \includegraphics[width=0.60\textwidth]{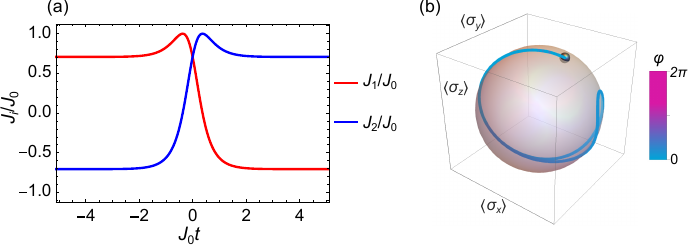}
    \caption{
    (a) Coupling controls and (b) Bloch-sphere dynamics for the separatrix solution with $\phi = 1$ at $k=\pi / 4$ in a finite window of time $ \sqrt K t \in[-4,4] $. 
    }
    \label{fig:Librating_solution}
\end{figure*}

Similarly to Fig.~3 in the main text, Fig.~\ref{fig:Librating_solution} shows the separatrix solution with $\phi = 1$ at $k=\pi / 4$ in a finite window of time $ \sqrt K t \in[-4,4] $. Note that the separatrix solution has no finite period and therefore can formally satisfy the endpoint periodicity condition only in infinite time.

\subsection{Half-period symmetry and Floquet winding}
\label{sec:supp_half_period}

We assume that a single Jacobi-type protocol is established at $k_{\rm opt}$ and applied to all momenta $k$. Let $\hat{V}_k = \hat{U}_k(T/2,0)$ and $\hat{U}_F(k) = \hat{U}_k(T,0)$. The Jacobi identities
\begin{equation}
\begin{gathered}
\operatorname{sn}(u+2\mathbf K|\phi)=-\operatorname{sn}(u|\phi),\quad
\operatorname{cn}(u+2\mathbf K|\phi)=-\operatorname{cn}(u|\phi),\\
\operatorname{dn}(u+2\mathbf K|\phi)=\operatorname{dn}(u|\phi)
\end{gathered}
\end{equation}
yield $(p,m)(t+T/2)=(-p,-m),(p,-m),(-p,m)$ for rotations, $K>0$ librations, and $K<0$ librations, respectively. Since $J_{1,2}=(p\pm m)/2$, these changes are implemented on the Bloch Hamiltonian via 
\begin{equation}\label{eq:supp_half_symmetry}
\begin{gathered}
\hat{H}_k(t+T/2) = \hat{M}_k \hat{H}_k(t) \hat{M}_k,\\
\hat{M}_k=\begin{cases}
\hat{\sigma}_z,&\text{rotation},\\
\hat{\Sigma}_+(k),&\text{libration},\ K>0,\\
\hat{\Sigma}_-(k),&\text{libration},\ K<0,
\end{cases}\qquad M_k^2=\id.
\end{gathered}
\end{equation}
Here $\hat{\Sigma}_\pm$ are defined in Eqs.(37-39) in the main text. 
For example, $\hat{\Sigma}_+ \hat{\sigma}_x \hat{\Sigma}_+=\cos k\,\hat{\sigma}_x + \sin k\,\hat{\sigma}_y$, while $\hat{\Sigma}_-$ gives the negative of this expression. Consequently,
\begin{equation}\label{eq:supp_Floquet_square}
\begin{aligned}
\hat{U}_k(T,T/2)
&=
\mathcal T \exp\!\left[-i\int_0^{T/2}
\hat{M}_k \hat{H}_k(t) \hat{M}_k\,dt\right]
=
\hat{M}_k \hat{V}_k \hat{M}_k,\\
\hat{U}_F(k) &= (\hat{M}_k \hat{V}_k)^2. 
\end{aligned}
\end{equation}
Writing $\hat{S}_k=\hat{M}_k \hat{V}_k$ and using $\det \hat{S}_k=-1$, we obtain $\Tr \hat{S}_k \in i\mathbb R$ and
\begin{equation}\label{eq:supp_Floquet_f}
\begin{aligned}
f(k) &= \frac i2\Tr \hat{S}_k\in[-1,1],\\
\operatorname{spec}\hat{U}_F(k) &= \{e^{\pm2i\arcsin f(k)}\}, 
\end{aligned}
\end{equation}
where $\text{spec}()$ denotes the spectrum of the operator. These Floquet eigenvalues yield a band winding 
when the corresponding rank-one Floquet eigenprojectors admit continuous periodic sewing through the degeneracies. For such a Floquet band, the pumped charge reads 
\begin{equation}\label{eq:supp_band_charge}
\begin{aligned}
Q_\nu^{\rm band}
=
\int_{-\pi}^{\pi}\frac{dk}{2\pi}
\langle\phi_\nu|i \hat{U}_F^\dagger \partial_k \hat{U}_F|\phi_\nu\rangle
=
\frac{T}{2\pi}\int_{-\pi}^{\pi}
\partial_k\varepsilon_\nu(k)\,dk=W_\nu.
\end{aligned}
\end{equation}
The second equality follows by differentiating $\hat{U}_F|\phi_\nu\rangle=e^{-i\varepsilon_\nu T}|\phi_\nu\rangle$.

For phase-closed rotations let $\mathcal P=m\pi$ (defined below) and denote the direction by $s_1=\pm1$. From the expression of the evolution operator \eqref{eq:halfturn} in Section VII below and $\hat{H}_{-k} = \hat{\sigma}_x \hat{H}_k \hat{\sigma}_x$,
\begin{equation}\label{eq:supp_rotation_f}
\begin{aligned}
f(0)&=f(\pi)=0,\quad f(-k)=-f(k),\\
f(k_{\rm opt})&=-s_1\cos(m\pi/2).
\end{aligned}
\end{equation}
When only the indicated transverse sheet exchanges occur, $|W_\nu|=2$ for even $m$ and $W_\nu=0$ for odd $m$. The shortest cycle $m=2$ has $W_\nu=\pm2$ in the protocols studied here, including the equal-period reverse-rotation branch $(N_\theta,s_1)=(3,+1)$. 
Additional crossings or higher-order tangencies can modify this rule. In particular, the higher-winding spectra shown at $k_{\rm opt}=\pi/2$ have zero winding.

For librations $\hat{M}_{k+2\pi}=-\hat{M}_k$, hence $\hat{S}_{k+2\pi}=-\hat{S}_k$. A periodically sewn rank-one band therefore requires an odd eigenvalue-sheet exchange at $|f|=1$. Momentum reflection pairs exchanges away from $k=0,\pi$. For $K>0$, direct integration of the commuting $k=0$ Hamiltonian over a half-cycle gives $|f(0)|=\left|\sin[\pi/(2\sqrt{\cos k_{\rm opt}})]\right|$, whereas $f(\pi)=0$; for $K<0$, the endpoints exchange roles; 
here we used $\int_0^{2\mathbf K}\operatorname{dn}(u|\phi)\,du=\pi$. 
Thus an exceptional single-band sewing is possible only when
\begin{equation}\label{eq:supp_lib_special}
|\cos k_{\rm opt}|=q^{-2},\quad q=3,5,7,\ldots, 
\end{equation}
subject to the libration existence condition \eqref{eq:lib_min_winding} below. Such special librations may have nonzero winding, whose integer value requires explicit sheet tracking; generically the individual-band winding is undefined.

At the same time, separatrix Jacobi solutions have no finite-period Floquet invariant.

\subsection{Higher-winding rotating-$\gamma$ solutions: Bloch-sphere trajectories and average current}

\begin{figure*}[ht!]
    \centering
    \includegraphics[width=0.99\textwidth]{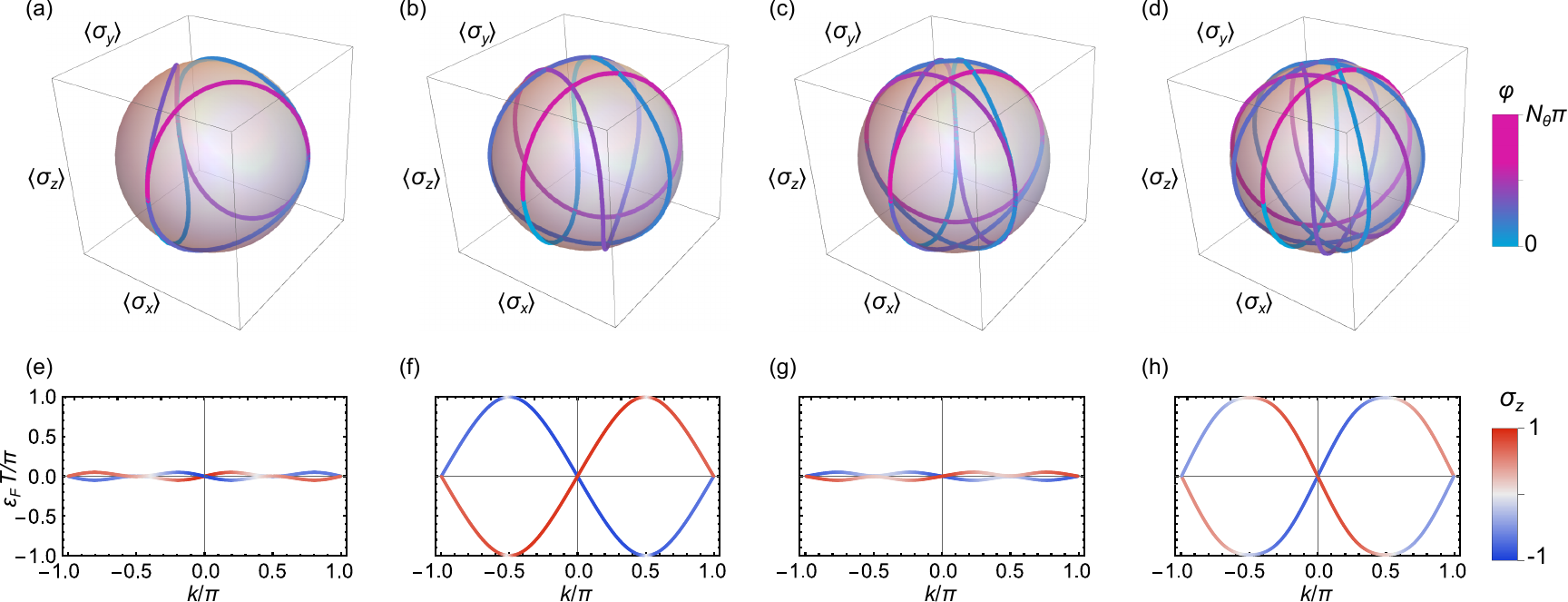}
    \caption{
    (a-d) Bloch sphere trajectories for higher-winding solutions with $N_\theta = 2$ (a), $N_\theta = 3$ (b), $N_\theta = 4$ (c), and $N_\theta = 5$ (d); 
    other parameters are similar to Fig.2 in the main text. 
    (e-h) Corresponding Floquet-Bloch spectra at $k_{\rm opt} = \pi/2$. Color codes the $\hat{\sigma}_z$ expectation value of the corresponding Floquet-Bloch eigenvectors. 
    }
    \label{fig:Floquet_higher_windings}
\end{figure*}

We plot Bloch sphere trajectories and Floquet-Bloch bands for the higher-winding solutions corresponding to integer $N_\theta > 1$ for $s_1=-1$ and $k_{\rm opt}=\pi/2$, see Fig.~\ref{fig:Floquet_higher_windings}. 
We find that for increasing $N_\theta$, the Bloch-sphere trajectory involves more self-crossings, while 
Floquet spectra have zero winding for $N_\theta>1$ in the displayed family. 
Note that there is a band degeneracy at $k_{\rm opt} = \pm \pi/2$ and $\varepsilon_{F} T = 0$ for all even $N_\theta$, and at $\varepsilon_{F} T = \pi$ for all odd $N_\theta$, consistent with the wavefunction per-period phase increment $\Delta_\beta = N_\theta \pi$ following from the trajectory closure condition discussed in the main text.

Examining the case $k=\pi/2$ in more detail, it can be shown that a non‑zero average current can only be achieved when $N_\theta=1$.
The solution for the phase is expressed in terms of the complete elliptic integral of the  $3^\text{rd}$ kind ($\Pi$). The condition for the closure of a periodic trajectory of the wave function in Hilbert space can be written as:
\begin{equation}
    \label{DeltaBeta_1}
    \Delta_\beta = \pm_{1} \pi \operatorname{sgn}(k) + \frac{4 L_0(1+\cos k)}{\Omega_0} \Pi\left(\left.-\frac{2 \cos k}{1-\cos k} \right\rvert\, \phi\right)
    , 
\end{equation}

We now show that at $k=\pi/2$, the largest time-averaged current is obtained
for the smallest winding, $N_\theta=1$.
Substituting $k=\pi/2$ into Eq.~\eqref{DeltaBeta_1} and using $\Pi(0|0)=\pi/2$, the phase
acquired over one period becomes
\begin{equation}
    \Delta_\beta=-\pi+\frac{4L_0}{\Omega_0}\,\Pi(0|0)=-\pi+\frac{2\pi L_0}{\Omega_0}.
\end{equation}
The closure condition $\Delta_\beta=\pi N_\theta$ then fixes the relation between the constants $L_0$ and $\Omega_0$ in terms of the winding number,
\begin{equation}
    2L_0=(N_\theta+1)\,\Omega_0.
\end{equation}
Upon substituting these relations into the expression for the current, all current frequencies become integer multiples of $\Omega_0$:
\begin{multline}
    j_{12}(t)= 2 J_1(t) \operatorname{Im}(\psi_1 \psi_2^*)=-\frac{J_0C^2\Omega_0^2}{2}\Big\{N_\theta(N_\theta+2)\big[\sin((N_\theta+3)\Omega_0t+\theta_0)+\sin((N_\theta+1)\Omega_0t+\theta_0)\big]\\
    +(N_\theta+2)^2\big[\sin((N_\theta+1)\Omega_0t+\theta_0)+\sin((N_\theta-1)\Omega_0t+\theta_0)\big]\Big\},
\end{multline}
with $C^{-2}=2(N_\theta+1)(N_\theta+2)\,\Omega_0^2$.
Averaging over the period nullifies every harmonic with a nonzero
integer multiple of $\Omega_0$, and only the term with frequency
$(N_\theta-1)\Omega_0$ can survive:
\begin{equation}
    \overline{j}_{12}
    =
    -\frac{N_\theta+2}{4(N_\theta+1)}\,J_0\sin\theta_0\;\delta_{N_\theta,1}.
\end{equation}
Hence, a non-zero period-average current arises only when $N_\theta=1$, with its maximum value $\overline{j}_{12} = 3J_0/8$ being reached at $\theta_0=-\pi/2$, which is consistent with the main text.
For $N_\theta>1$ the period-averaged current vanishes identically, independently of the phase $\theta_0$.

\subsection{Shortest period among the rotating-$\gamma$ solutions and period divergence at $k = 0, \pm \pi$}
At fixed $0<k<\pi$ with the sign choice $s_1=\pm1$, we write the phase acquired during the cycle as
\begin{equation}\label{eq:rotation_phase_P}
\Delta_\alpha=-s_1\pi-\mathcal P(x,k).
\end{equation}
\begin{equation}\label{eq:P_elliptic}
\mathcal P(x,k)=\frac{4L_0(1+\cos k)}{\Omega_0}
\Pi\!\left(-\frac{2\cos k}{1-\cos k}\,\middle|\,\phi\right),
\end{equation}
where $x=\Omega_0^2$, $\phi=K/x$. 
We introduce
\begin{equation}
\begin{aligned}
A&=\sqrt2J_0\cos\frac k2,\qquad
B=\sqrt2J_0\sin\frac k2,\\
\Lambda&=\sqrt{x+4B^2},\qquad K=4(A^2-B^2).
\end{aligned}
\end{equation}
and $w_x(\gamma)=\sqrt{x-K\sin^2\gamma}$, $R^2(\gamma)=B^2\cos^2\gamma+A^2\sin^2\gamma$. The modulation period and phase integral are
\begin{equation}
T(x)=\int_0^{2\pi}\frac{d\gamma}{w_x(\gamma)},\qquad
\mathcal P=\frac{AB\Lambda}{2}
\int_0^{2\pi}\frac{d\gamma}{R^2(\gamma)w_x(\gamma)}.
\end{equation}
Since $\Lambda^2-w_x^2=4R^2(\gamma)$, differentiation gives
\begin{equation}\label{eq:P_elliptic_derivative}
\frac{d\mathcal P}{dx}=-\frac{AB}{\Lambda}I_3,
\quad\frac{dT}{dx}=-\frac12I_3,
\quad I_3=\int_0^{2\pi}\frac{d\gamma}{w_x^3(\gamma)}>0.
\end{equation}
Therefore
\begin{equation}\label{eq:P_T_monotonicity}
\frac{d\mathcal P}{dT}=\frac{2AB}{\Lambda}>0.
\end{equation}
As $x\to\infty$, $T\to0$ and $\mathcal P\to\pi$; thus $\mathcal P>\pi$ for every finite-period rotation. Writing $\Delta_\alpha=-N_\theta\pi$, closure requires $\mathcal P=(N_\theta-s_1)\pi$. The smallest admissible value is $\mathcal P=2\pi$, realized by $(N_\theta,s_1)=(1,-1)$ or $(3,+1)$; the next value is $3\pi$, corresponding to $(2,-1)$ or $(4,+1)$. All larger admissible values require larger $T$, proving
\begin{equation}
T_{N_\theta}^{\rm rot}\ge T_1^{\rm rot}. 
\end{equation}

The period divergence at $k=0, \pm \pi$ follows from the same derivative formula. 
Indeed, $\Lambda>2\max(A,B)$, so $0<d\mathcal P/dT<\min(A,B)$ and, using $\mathcal P(0)=\pi$,
\begin{equation}\label{eq:rotation_period_lower_bound}
\begin{gathered}
\mathcal P-\pi<\min(A,B)\,T,\\
T>\frac\pi{\min(A,B)}
=\frac\pi{\sqrt2J_0\min\{\sin(k/2),\cos(k/2)\}}.
\end{gathered}
\end{equation}
The last inequality holds for every finite phase-closed rotation ($\mathcal P\ge2\pi$), proving $T\to\infty$ as $k\to0,\pi$.

\subsection{Minimum phase winding and shortest period for librations}
For $0<k<\pi$, $k\ne\pi/2$, define $S=\max(A,B)$, $D_{\rm w}=\min(A,B)$ and $a=(S^2-D_{\rm w}^2)/D_{\rm w}^2>0$. 
For either sign of $K$, the full-cycle phase satisfies 
\begin{equation}\label{eq:lib_winding_phase}
|\Delta_\alpha|=\frac{4S}{\sqrt{|K|}}
\sqrt{1+a\phi}\,\Pi(-a\phi|\phi),
\end{equation}
where $0<\phi<1$. Using the integral representation of $\Pi$ and the substitution $\tan\vartheta=\tan t/\sqrt{1+a\phi}$ yields
\begin{equation}
\begin{aligned}
\sqrt{1+a\phi}\,\Pi(-a\phi|\phi)
=
\int_0^{\pi/2}
\sqrt{\frac{1+a\phi\cos^2t}
{1+\phi(a\cos^2t-\sin^2t)}}\,dt.
\end{aligned}
\end{equation}
The denominator is positive, and
\begin{equation}
\begin{aligned}
\frac\partial{\partial\phi}
\left[\frac{\phi\sin^2t}
{1+\phi(a\cos^2t-\sin^2t)}\right]
=
\frac{\sin^2t}
{[1+\phi(a\cos^2t-\sin^2t)]^2}\ge0.
\end{aligned}
\end{equation}
Hence $|\Delta_\alpha|$ increases strictly with $\phi$. Its limits are
\begin{equation}
\begin{aligned}
\lim_{\phi\to0}\frac{|\Delta_\alpha|}\pi
&=\frac{2S}{\sqrt{|K|}}\equiv r(k) = \sqrt{\frac{1+|\cos k|}{2|\cos k|}},\\
\lim_{\phi\to1}|\Delta_\alpha|&=\infty.
\end{aligned}
\end{equation}
Since $\phi=0$ is stationary, a nontrivial one-cycle libration with $\Delta_\alpha=-n\pi$ exists when $n>r(k)$; therefore
\begin{equation}\label{eq:lib_min_winding}
n_{\min}(k)
=
\left\lfloor
\sqrt{\frac{1+|\cos k|}{2|\cos k|}}
\right\rfloor+1.
\end{equation}
Finally, $T_{\rm lib}(\phi)=4\mathbf K(\phi)/\sqrt{|K|}$ increases strictly because
\begin{equation}
\frac{d\mathbf K}{d\phi}
=\frac12\int_0^{\pi/2}
\frac{\sin^2u\,du}{(1-\phi\sin^2u)^{3/2}}>0.
\end{equation}
Thus each admissible $n$ fixes a unique libration amplitude, and the smallest $n$ yields the shortest phase-closed libration at fixed $k$.

\section{VI. Upper bound on the parameter $\zeta$ and its saturation for cyclic transport at fixed Bloch momentum $k$}

In this section, we examine the ways to maximize $\zeta$ parameter, which quantifies the efficiency of charge transfer in the protocol. We consider the two-band SSH Bloch Hamiltonian
\begin{equation}
H_k(t)=
\begin{pmatrix}
0 & J_1(t)+J_2(t)e^{-ik}\\
J_1(t)+J_2(t)e^{ik} & 0
\end{pmatrix},
\label{eq:H}
\end{equation}
where $J_1(t),J_2(t)$ are real controls satisfying
\begin{equation}
J_1^2(t)+J_2^2(t)=J_0^2.
\label{eq:constraint}
\end{equation}
The periodic part of the Bloch function
\begin{equation}
|\psi(t)\rangle=
\begin{pmatrix}\psi_1(t)\\\psi_2(t)\end{pmatrix},
\qquad
|\psi_1|^2+|\psi_2|^2=1,
\end{equation}
satisfies the Schrödinger equation $i\partial_t|\psi\rangle=H_k|\psi\rangle$. The signed intra-cell and inter-cell currents read
\begin{align}
j_{12}(t)
&=2J_1(t)\operatorname{Im}
  [\psi_1(t)\psi_2^*(t)],
\label{eq:j1}\\
j_{21}(t)
&=2J_2(t)\operatorname{Im}
  [\psi_2(t)(\psi_1(t)e^{ik})^*].
\label{eq:j2}
\end{align}
We require that the state evolves cyclically:
\begin{equation}
|\psi(T)\rangle=e^{i\chi}|\psi(0)\rangle,
\qquad T>0.
\label{eq:cyclic}
\end{equation}
Its transported charge and parameter $\zeta$ are
\begin{equation}
Q=\int_0^T j_{12}(t)\,dt,
\qquad
\zeta=\frac{Q}{J_0T}.
\label{eq:gamma}
\end{equation}

In the following, we prove that for every admissible real control protocol satisfying Eq.~\eqref{eq:constraint} and every normalized cyclic pure state satisfying Eq.~\eqref{eq:cyclic},
\begin{equation}
|\zeta(k)|
\leq
\frac12\sqrt{1+|\cos k|}.
\label{eq:bound}
\end{equation}
Furthermore, we show below that the bound is saturated by a suitable constant-coupling protocol and the stationary eigenstate of the associated static Bloch Hamiltonian.

We parametrize the density matrix
\begin{equation}
\hat{\rho}=|\psi\rangle\langle\psi|
=\frac12(\hat{I}+s_x \hat{\sigma}_x+s_y \hat{\sigma}_y+s_z \hat{\sigma}_z)
\label{eq:rho}
\end{equation}
with coefficients
\begin{equation}
s_i=\operatorname{Tr}(\hat{\rho} \hat{\sigma}_i)
=\langle\psi|\hat{\sigma}_i|\psi\rangle.
\label{eq:si}
\end{equation}
Specifically, $ s_x=2\operatorname{Re}(\psi_1^*\psi_2) $, $s_y=2\operatorname{Im}(\psi_1^*\psi_2) $, $s_z=|\psi_1|^2-|\psi_2|^2 $, such that $ s_x^2+s_y^2+s_z^2 = 1 $. In particular, $ s_x^2+s_y^2\leq1 $.
Then, the currents~\eqref{eq:j1}-\eqref{eq:j2} could be expressed as
\begin{equation}
j_{12}=-J_1s_y.
\label{eq:current1}
\end{equation}
and
\begin{align}
j_{21}
=
J_2\operatorname{Im}[e^{-ik}(s_x+is_y)]
=
J_2(-s_x\sin k+s_y\cos k).
\label{eq:current2}
\end{align}
Thus,
\begin{equation}
j_{12}+j_{21}
=-J_2\sin k\,s_x
+(-J_1+J_2\cos k)s_y.
\label{eq:sum}
\end{equation}

On the other hand, writing the Schr\"odinger equation for $\psi_1$ and its complex-conjugate version, multiplying by $\psi_1^*$ and $\psi_1$, respectively, and summing up these equations, we obtain
\begin{align}
\frac{d|\psi_1|^2}{dt}
=2\operatorname{Im}
 \left[
 (J_1+J_2e^{-ik})\psi_1^*\psi_2
 \right]
=
-j_{12}+j_{21}.
\label{eq:continuity}
\end{align}
Integrating over the complete cycle,
\begin{equation}
|\psi_1(T)|^2-|\psi_1(0)|^2
=-\int_0^Tj_{12}\,dt+\int_0^Tj_{21}\,dt.
\end{equation}
The wavefunction cyclicity requirement implies $|\psi_1(T)|^2=|\psi_1(0)|^2$, hence for such cyclic states 
\begin{equation}
\int_0^Tj_{12}\,dt=\int_0^Tj_{21}\,dt=Q.
\label{eq:equalcurrents}
\end{equation}
Therefore,
\begin{equation}
2Q=\int_0^T(j_{12}+j_{21})\,dt.
\label{eq:twiceQ}
\end{equation}
For convenience, we denote the real-valued quantities appearing in Eq.~\eqref{eq:sum} as
\begin{equation}
a=-J_2\sin k,
\qquad
b=-J_1+J_2\cos k,
\end{equation}
such that $ j_{12} + j_{21} = a s_x + b s_y $. The identity $ (a^2+b^2)(s_x^2+s_y^2) -(as_x+bs_y)^2 = (as_y-bs_x)^2 \geq 0 $ implies the Cauchy--Schwarz inequality
\begin{equation}
\label{eq:bond_current_bound}
{
\begin{aligned}
|j_{12}+j_{21}|&=|as_x+bs_y|\\
&\leq \sqrt{a^2+b^2}\sqrt{s_x^2+s_y^2}\\
&\leq\sqrt{J_0^2-2J_1J_2\cos k}.
\end{aligned}}
\end{equation}
Furthermore, since $(|J_1|-|J_2|)^2\geq0$, we obtain $ 2|J_1J_2| \leq J_1^2+J_2^2=J_0^2 $, thus, $ -2J_1J_2\cos k \leq 2|J_1J_2|\,|\cos k| \leq J_0^2|\cos k| $. Combining this with Eq.~\eqref{eq:bond_current_bound} gives
\begin{equation}
|j_{12}(t)+j_{21}(t)|
\leq J_0\sqrt{1+|\cos k|}.
\label{eq:instantbound}
\end{equation}
Using Eq.~\eqref{eq:twiceQ} and the triangle inequality,
\begin{equation}
{
\begin{aligned}
2|Q|&=\left|\int_0^T(j_{12}+j_{21})\,dt\right|\\
&\leq\int_0^T|j_{12}+j_{21}|\,dt\\
&\leq J_0T\sqrt{1+|\cos k|}.
\end{aligned}}
\end{equation}
Dividing by $2J_0T$ finally gives the bound Eq.~\eqref{eq:bound}.

To show that the bound is saturated by the constant equal-modulus couplings protocols, we consider the interval of interest $0<k<\pi$ ($\sin k \geq 0$; negative-$k$ solutions follow by conjugation of the Hamiltonian with $\sigma_x$) and choose the protocol
\begin{equation}
J_1=\frac{J_0}{\sqrt2},
\qquad
J_2=\eta\frac{J_0}{\sqrt2},
\qquad
\eta=
\begin{cases}
-1,&\cos k\geq0,\\
+1,&\cos k<0.
\end{cases}
\label{eq:optimalJ}
\end{equation}
Thus $\eta\cos k=-|\cos k|$. The Hamiltonian~\eqref{eq:H} in this case is time-independent and reads
\begin{equation}
\hat{H}_k=h_x \hat{\sigma}_x + h_y \hat{\sigma}_y,
\end{equation}
where
\begin{equation}
h_x=\frac{J_0}{\sqrt2}(1+\eta\cos k),
\qquad
h_y=\eta\frac{J_0}{\sqrt2}\sin k.
\end{equation}
The eigenvalues are $\pm E$, with
\begin{align}
E
=
\sqrt{h_x^2+h_y^2}
=
J_0\sqrt{1-|\cos k|}
.
\label{eq:E}
\end{align}
As the evolving state, we choose the normalized eigenstate with eigenvalue $-\eta E$. Its Bloch vector is
\begin{equation}
\mathbf s
= - \eta (h_x,h_y,0)/E.
\label{eq:eigenstate}
\end{equation}
Since the Hamiltonian is constant,
\begin{equation}
|\psi(t)\rangle=e^{+ i \eta E t}|\psi(0)\rangle,
\end{equation}
thus this state is effectively cyclic up to phase for any $T>0$. Substituting Eq.~\eqref{eq:eigenstate} into the currents~\eqref{eq:current1}-\eqref{eq:current2} gives
\begin{align}
j_{12}
&=-J_1s_y
= \eta \frac{J_1J_2\sin k}{E}
= \frac{J_0^2\sin k}{2E},
\\
j_{21}
&=
J_2(-s_x\sin k+s_y\cos k)
=
\eta \frac{J_1J_2\sin k}{E}
=
\frac{J_0^2\sin k}{2E}.
\end{align}
Using Eq.~\eqref{eq:E},
\begin{align}
j_{12}=j_{21}
=\frac{J_0}{2}
  \frac{\sin k}{\sqrt{1-|\cos k|}}
=
\frac{J_0}{2}\sqrt{1+|\cos k|}
,
\label{eq:saturationcurrent}
\end{align}
which finally gives the pumped charge $ Q = (J_0 T / 2) \sqrt{1+|\cos k|} $, so that the bound~\eqref{eq:bound} is indeed saturated:
\begin{equation}
\zeta(k)
=
\frac12\sqrt{1+|\cos k|}.
\end{equation}

At $k=0$ and $k=\pi$, the saturating configuration above has $E=0$, so its eigenvector formula changes accordingly. We choose $J_1=-J_2=J_0/\sqrt2$ at $k=0$ or $J_1=J_2=J_0/\sqrt2$ at $k=\pi$, and a constant spinor with $s_y=-1$. Then 
$j_{12}=j_{21}=J_0/\sqrt2$, also attaining the bound. 
Note that these saturating Hamiltonian eigenstates are distinct from the balanced constant-coupling Lax solutions: the latter traverse a Bloch-sphere great circle with period $T=\pi/E$ and have zero transported charge during the period.

\section{VII. Optimal gates reconstruction and proofs of global optimality}\label{sec:suppl_gates}

\subsection{Gate reconstruction from the Lax eigenvectors}
For $0<k<\pi$, 
we utilize $A$, $B$, $\Lambda$, $K$ and $R(\gamma)$ as defined in Sec.~V. 
Removing the phase of the first Lax eigenvector in Eqs.~\eqref{alpha_SSH}--\eqref{beta_SSH}, we obtain
\begin{equation}\label{eq:eigenframe}
\begin{gathered}
q(t)=\sqrt{\frac{2}{\Lambda[\Lambda+\Omega(t)]}}
\begin{pmatrix}J_2(t)-J_1(t)e^{-ik}\\
i[\Lambda+\Omega(t)]/2\end{pmatrix},\\
\hat{W}(t)=\bigl(q(t),-i\sigma_yq^*(t)\bigr)\in SU(2).
\end{gathered}
\end{equation}
The evolution operator in the main text then 
becomes
\begin{equation}\label{eq:gate}
\hat{U}_k(T) = \hat{W}(T)
\begin{pmatrix}e^{i\Delta\theta_\alpha}&0\\0&e^{-i\Delta\theta_\alpha}\end{pmatrix}
\hat{W}^\dagger(0),
\end{equation}
where
\begin{equation}\label{eq:gate_theta}
\Delta\theta_\alpha=-\int_0^T
\frac{2J_0^2\sin k}{\Lambda+\Omega(t)}\,dt.
\end{equation}

We introduce the continuously unwrapped angle $\varphi(\gamma)=\arg[B\cos \gamma-iA\sin \gamma]$, so that $\varphi'(\gamma)=-AB/R^2(\gamma)$. Since $\Omega=-\dot\gamma$, $\Lambda^2-\Omega^2=4R^2(\gamma)$, and $2J_0^2\sin k=2AB$, we have
\begin{equation}
\begin{aligned}
\dot\theta_\alpha
&=-\frac{AB(\Lambda-\Omega)}{2R^2(\gamma)}
=
-\frac{AB\Lambda}{2R^2(\gamma)}
+\frac12\dot\varphi(\gamma).
\end{aligned}
\end{equation}
Hence
\begin{equation}\label{eq:phase}
\begin{gathered}
\Delta\theta_\alpha=-\mathcal P+
\frac{\varphi(\gamma_T)-\varphi(\gamma_0)}{2},\\
\mathcal P=\frac{AB\Lambda}{2}
\int_0^T\frac{dt}{R^2(\gamma(t))}.
\end{gathered}
\end{equation}
This identity holds for all Jacobi-type controls.

For an increasing rotating arc $a=\gamma_0\le\gamma_T=b$, put $\mu=K/x$ and $n=-K/(4B^2)$. The first integral $\dot\gamma^2=x-K\sin^2\gamma$ provides
\begin{equation}\label{eq:elliptic}
\begin{aligned}
T&=\frac{F(b|\mu)-F(a|\mu)}{\sqrt x},\\
\mathcal P&=\frac{A\Lambda}{2B\sqrt x}
\left[\Pi(n;b|\mu)-\Pi(n;a|\mu)\right].
\end{aligned}
\end{equation}
Here $F$ and $\Pi$ are incomplete elliptic integrals, continued along the unwrapped angular path. {For a decreasing arc the same positive-duration integrals are evaluated with reversed angular limits and $dt=-d\gamma/w_x(\gamma)$.} For librations, substituting the preceding Jacobi functions into Eq.~\eqref{eq:phase} yields
\begin{equation}\label{eq:libphase}
\mathcal P=\begin{cases}
\displaystyle\frac{A\Lambda}{2B\sqrt K}
\Delta\Pi\!\left(-\frac{x}{4B^2};\operatorname{am}u
\,\middle|\,\frac{x}{K}\right),&K>0,\\[9pt]
\displaystyle\frac{B\Lambda}{2A\sqrt{-K}}
\Delta\Pi\!\left(-\frac{x-K}{4A^2};\operatorname{am}u
\,\middle|\,\frac{x-K}{-K}\right),&K<0.
\end{cases}
\end{equation}
Here $u=\sqrt{|K|}(t-t_0)$ and $\Delta$ means final minus initial values with continuously tracked elliptic amplitude. 

For either separatrix,
\begin{equation}\label{eq:sep_gate_phase}
\mathcal P=cT+\frac12\left[
\arctan\frac{\sqrt{|K|}\tanh u}{2c}
\right]_{u_0}^{u_T},
\end{equation}
where $c=B$ for $K>0$ and $c=A$ for $K<0$. Although the complete separatrix has infinite period, its finite arcs yield well-defined gates. 

For stationary solutions $\hat{U}_k(T)=e^{-i \hat{H}_k T}$.

\subsection{Global optimality of the $-i\hat{\sigma}_z$ gate}
For $\hat{G}_Z=-i \hat{\sigma}_z$, the Lax endpoint condition $\hat{L}_k(T)=\hat{G}_Z \hat{L}_k(0) \hat{G}_Z^\dagger$ gives $J_{1,2}(T)=-J_{1,2}(0)$ and $\Omega(T)=\Omega(0)$; thus $\gamma_T-\gamma_0=r\pi$ with odd integer $r$. The angular span of each nontrivial libration is strictly smaller than $\pi$; separatrices reach the required span only asymptotically, and stationary trajectories do not move in $\gamma$. Hence a finite-time minimizing trajectory must rotate.

For an increasing half-turn $a\to a+\pi$, the phase-free frame obeys
\begin{equation}
\hat{W}(T)=\hat{\sigma}_z \hat{W}(0)\operatorname{diag}(-1,1),
\qquad\varphi(a+\pi)-\varphi(a)=-\pi.
\end{equation}
Consequently $\Delta\theta_\alpha=-\Phi(x)-\pi/2$ and Eq.~\eqref{eq:gate} gives
\begin{equation}\label{eq:halfturn}
\hat{U}_x(a,a+\pi)=i \hat{\sigma}_z
\left[\cos\Phi(x)\,\hat{\id}
-i\sin\Phi(x)\frac{\hat{L}_k(a)}{L_0}\right].
\end{equation}
Here $\Phi$ is defined by {Eq.(129)} 
in the main text. Since 
$\hat{L}_k(a)$ is 
generally 
nonzero for $J_0>0$ and $0<k<\pi$, $\hat{U}_x=-i\sigma_z$ requires $\Phi=(2\ell+1)\pi$. The shortest single half-turn has $\Phi(x_*)=\pi$.

By $\pi$-periodicity of the integrands, $\tau=T_{\rm rot}/2$ and $\Phi=\mathcal P/2$. Thus Eq.~\eqref{eq:P_T_monotonicity} implies
\begin{equation}\label{eq:convex}
\begin{aligned}
\frac{d\Phi}{d\tau}&=\frac{2AB}{\Lambda}>0,
\qquad \Phi(0)=\frac\pi2,\\
\frac{d^2\Phi}{d\tau^2}
&=\frac{2AB}{\Lambda^3 I_3}>0,
\quad I_3=\int_0^\pi\frac{dg}{w_x^3(g)}>0.
\end{aligned}
\end{equation}
Therefore $\Phi(x)$ decreases strictly from $+\infty$ to $\pi/2$ as $x$ grows from $\max(0,K)$ to infinity, and $\Phi(x_*)=\pi$ has exactly one root.

It remains to exclude reverse rotations and multiple half-turns. Let $r=2m+1>0$ be the number of half-turns. {For a reverse rotation, $\Delta\varphi=+r\pi$; for a forward rotation $\Delta\varphi=-r\pi$. Using Eq.~\eqref{eq:phase} and the frame transformation above for odd $r$ gives}
\begin{equation}
\label{eq:Z_multiturn}
\hat{U}_{\pm r}=\pm i(-1)^m \hat{\sigma}_z
\left[\cos(r\Phi)\,\hat{\id}
-i\sin(r\Phi)\frac{\hat{L}_k(a)}{L_0}\right],
\end{equation}
where $+$ ($-$) denotes increasing (decreasing) $\gamma$. The target gate requires $r\Phi=\ell\pi$, with integer $\ell$ constrained by
\begin{equation}
\ell\equiv\begin{cases}
m+1\pmod 2,&+r,\\m\pmod 2,&-r.
\end{cases}
\end{equation}
Since $\Phi>\pi/2$, the smallest admissible integer is $\ell_{\min}=(r+1)/2$ for forward motion and $(r+3)/2$ for reverse motion. In particular, a reversed single half-turn needs $\Phi=2\pi$ and lasts longer than $\tau_*:=\tau(x_*)$. For any odd $r\ge3$, strict convexity and $\Phi(0)=\pi/2$, $\Phi(\tau_*)=\pi$ yield
\begin{equation}\label{eq:Z_convex_bound}
\Phi(\tau_*/r)
<\left(1-\frac1r\right)\frac\pi2+\frac\pi r
=\frac{\pi(r+1)}{2r}.
\end{equation}
The endpoint requires $\Phi\ge\pi(r+1)/(2r)$; monotonicity therefore forces $r\tau>\tau_*$. All competing normal extremals have thus been excluded. {Since the two control directions and their commutator generate the contact distribution on $\SU$, there are no nontrivial abnormal time minimizers. Hence the Jacobi half-turn is globally time-optimal among all admissible protocols, including nonsmooth competitors.}

Every subarc of the globally minimizing half-turn is minimizing for its own operator endpoint; otherwise substitution by a faster realization would shorten the complete gate. Thus $x=x_*(k)$ and $a\le b\le a+\pi$ define the stated continuous two-parameter family of globally minimum-time gates, with the operator and duration given by Eqs.~\eqref{eq:gate}--\eqref{eq:elliptic}.

\subsection{Global optimality of the stationary gate families}
The stationary configurations $J_1=\pm J_2=J_0/\sqrt2$ yield $\hat{H}_+=A \hat{\Sigma}_+$ and $\hat{H}_-=B\hat{\Sigma}_-$. For them $\Omega=0$, and Eq.~\eqref{theta_beta-dot} gives $\dot\theta_\alpha=-J_0^2/L_0=-A$ or $-B$, respectively. Thus Eq.~\eqref{eq:gate} reduces to $\hat{U}_\pm(T)=e^{-iE_\pm T\hat{\Sigma}_\pm}$. Let $D=\max(A,B)$ and $d=\min(A,B)$. For arbitrary admissible controls $\|\hat{H}_k(t)\|\le D$. Since the $\SU$ geodesic distance from $\hat{\id}$ to $e^{-i\theta \hat{\Sigma}_D}$ is $\theta$ for $0\le\theta\le\pi$,
\begin{equation}
T\ge\theta/D.
\end{equation}
The constant strong-axis protocol saturates this inequality.

We choose rotated Pauli coordinates with $\hat{\sigma}_x'=\hat{\Sigma}_D$ and $\hat{\sigma}_y'=\hat{\Sigma}_d$, and the corresponding $\hat{\sigma}_z'$ completing the Pauli algebra. In this basis, $\hat{H}_k=\hat{h}_x \hat{\sigma}_x' + \hat{h}_y \hat{\sigma}_y'$ with $|h_y|\le d$. 
Writing $\hat{U}_k \hat{\sigma}_x' \hat{U}_k^\dagger=\textbf{n} \cdot \hat{\boldsymbol{\sigma}}'$ gives $\dot n_x=2h_yn_z$. Hence, for $\eta=\arccos n_x$,
\begin{equation}
|\dot\eta|=\left|\frac{2h_yn_z}{\sqrt{1-n_x^2}}\right|
\le2d.
\end{equation}
{At the poles the same bound holds by continuity.} The target gate $e^{-i\theta\hat{\Sigma}_d}$ has $\eta(T)=2\theta$ when $0\le\theta\le\pi/2$, so $T\ge\theta/d$. The constant weak-axis control saturates this bound. Both global certificates reproduce Eq.~(134) in the main text. 

\subsection{Optimality beyond the established families}
A complete characterization of the remaining time-optimal gates requires determining the first Maxwell points, where distinct extremals reach the same operator endpoint at equal time, and conjugate points, where the extremal endpoint map becomes singular. 
The certificates for the special cases derived above establish global optimality without requiring this full classification.


\renewcommand{\addcontentsline}[3]{}